\documentclass[aps,pre,reprint,groupedaddress,amsmath,amssymb,longbibliography,floatfix,raggedbottom]{revtex4-2}
\usepackage[T1]{fontenc}
\usepackage[utf8]{inputenc}
\usepackage{xcolor}
\usepackage[normalem]{ulem}
\usepackage{graphicx}
\usepackage{tikz}
\usetikzlibrary{decorations.markings}
\tikzset{momentum/.style={postaction={decorate},
  decoration={markings,mark=at position #1 with {\arrow{>}}}}}

\makeatletter
\newenvironment{articlecaption}[1]{\def\@captype{#1}\centering}{\par}
\makeatother

\newcommand{\articlewidestart}{\par\onecolumngrid\addvspace{7pt}}
\newcommand{\articlewideend}{\par\addvspace{7pt}\twocolumngrid}

\usepackage[hidelinks]{hyperref}

\hypersetup{
  pdftitle={Strict and full derivative expansions at sixth order in the three-dimensional Ising model},
  pdfauthor={Gonzalo De Polsi}
}

\begin{document}
\title{Strict and full derivative expansions at order $O(\partial^6)$ in the three-dimensional Ising model}
\author{Gonzalo De Polsi}
\email{gonzalo.depolsi@fcien.edu.uy}
\affiliation{Instituto de Física, Facultad de Ciencias, Universidad de la República, Iguá 4225, Montevideo, Uruguay}

\begin{abstract}
How much can the calculation of universal quantities be simplified without compromising accuracy? We address this question for the three-dimensional Ising universality class using the derivative expansion of the functional renormalization group through sixth order in spatial derivatives. At a given order, each interaction vertex is approximated by a polynomial in momenta. Multiplying these polynomials in the flow equations can produce terms whose total degree in the internal and external momenta exceeds the chosen order. The full prescription retains these contributions while the strict prescription discards them, but both evolve the same field-dependent couplings. We present the first full sixth-order calculation with functional field dependence for this universality class and introduce a continuous interpolation between the two prescriptions to distinguish the effects of these additional terms from regulator dependence. The two prescriptions yield closely agreeing estimates of the anomalous dimension $\eta$ and the correlation-length exponent $\nu$. The leading correction-to-scaling exponent $\omega$ is more sensitive to the discarded terms: retaining them helps stabilize its regulator dependence, although the strict prescription also yields reasonable estimates with suitable regulator choices. At sixth order, the strict prescription substantially reduces equation complexity and lowers the computation time of the numerical implementation. These results clarify the benefits and limitations of this simplification and support its use in extending the derivative expansion to higher orders and more complex physical systems.
\end{abstract}
\maketitle

\section{Introduction}\label{sec:intro}

A small change in the accuracy and precision for the calculation of a critical quantity, such as critical exponents, can require a large increase in the cost of computing it. The three-dimensional Ising universality class offers an unusually clean way to judge that trade-off. The dimensions of its two leading even scalar operators and its order-parameter dimension are known independently with great accuracy, and they probe different aspects of a renormalization-group calculation. A procedure can capture the growth of the correlation length accurately while resolving more poorly the slower decay of the leading irrelevant perturbation which controls the corrections that complicate the computation of exponents from finite systems~\cite{Hasenbusch2010,Chang2025,Simmons2017}.

The functional renormalization group (FRG) follows how the effective action $\Gamma_k$ changes as fluctuations of successively longer wavelength are included. A single flow connects the microscopic interactions to the macroscopic effective action. This approach permits the identification of fixed points and perturbations around them without expanding in the strength of the interactions. There are many applications of the FRG to systems ranging from equilibrium statistical mechanics, quantum many-body problems to systems out of equilibrium, see~\cite{Dupuis2021} for a recent review on applications.

In a nutshell, the FRG consists of incorporating a scale-dependent regulator $R_k(q^2)$ that suppresses long-wavelength fluctuations ($q\lesssim k$) and leaves short-wavelength fluctuations ($q\gtrsim k$) essentially unaffected~\cite{Polchinski1984,Wetterich1993,Morris1994}. The regulator vanishes as $k\to0$ and at finite $k$ it gives the long-wavelength modes an effective gap. For sufficiently regular regulators, this gap motivates a Taylor expansion of the vertices around zero external momenta~\cite{Kallen1952,Lehmann1954,Balog2019}.

The derivative expansion (DE) is an ansatz for the scale-dependent effective action $\Gamma_k[\phi]$. At order $s$ it retains all independent local terms with at most $s$ spatial derivatives. Taking functional derivatives of this ansatz about a uniform field then gives vertices that are polynomials of degree at most $s$ in their momenta. Each order introduces new momentum structures while allowing arbitrary dependence on a constant background field. Calculations of Ising and $O(N)$ critical exponents and universal amplitude ratios illustrate how much information can be obtained at low orders~\cite{MorrisDE1994,Gersdorff2001,Balog2019,DePolsi2020,DePolsi2021}. Balog \textit{et al.}\ observed that exponent curves can steepen as a regulator parameter is varied even when estimates optimized over different regulator families move closer together~\cite{Balog2019,RegDep2022} and to reference values. Morris identified divergent contributions at high derivative orders in two-loop massless scalar perturbation theory with smooth cutoffs and argued that the DE is asymptotic~\cite{Morris2026}. The question of how early such behavior could affect an individual exponent at the three-dimensional fixed point remains an open question.

At a finite order the regulator scale usually parametrized as $\alpha$ alters predictions for universal quantities~\cite{CanetPMS}. For the regulator families used here, $R_k(q^2)=\alpha Z_k k^2 r(q^2/k^2)$, with $r(0)=1$. Thus $\alpha$ varies the strength of the regulator at fixed $k$ and fixed shape $r$, and $Z_k$ denotes the field normalization at the reference field. Instead of considering just $\alpha$ as a tuning parameter in the DE, multi-parameter dependence was also studied \cite{Codello2026,IbanezThesis2026} finding that it may be important to consider its contribution when going to increasing orders of the DE. In order to fix such parameters, two criteria were proposed using information internal to the calculation. The principle of minimal sensitivity (PMS) selects a stationary prediction as a function of $\alpha$ and can give different optima for different exponents~\cite{PMS,CanetPMS}, and it can even present multiple optima for a given quantity or no optimum at all~\cite{DePolsi2020}. The principle of maximal conformality (PMC) instead selects a regulator by minimizing the violation of a projected special-conformal Ward identity ~\cite{PMC2020,Composite2024,Conformal2026}. In this work, we use PMS and a single parameter to compare exponents. A homogeneous source suffices for the spectrum studied here and resolving the momentum carried by that source would provide an additional conformal test of the projected flow \cite{Composite2024,Cabrera2025,Conformal2026}.

Even with the regulator and the action fixed, two prescriptions for projecting the flow appear in the literature when implementing the DE. For a $\mathbb Z_2$-symmetric theory with a single field the distinction first appears at second order (DE2), where the ansatz for the effective action takes the form:
\begin{equation}
    \Gamma_k^{\mathrm{DE2}}[\phi]=\int d^3x\,\left[U_k(\phi)+\tfrac12 Z_k(\phi)(\nabla\phi)^2\right].
\end{equation}

The FRG evolution equation for the two point vertex function takes the form: 
\begin{equation}
\partial_t\Gamma_k^{(2)}(p)
=
\begin{tikzpicture}[x=1cm,y=1cm,baseline={([yshift=-.5ex]axis)},
                    line width=.65pt, every node/.style={font=\scriptsize}]
  \coordinate (axis) at (0,0);
  \draw[momentum=.44] (-1.19,0) -- (-.54,0);
  \draw[momentum=.44] ( 1.19,0) -- ( .54,0);
  \node[above=2pt,inner sep=0pt] at (-.98,0) {$p$};
  \node[above=2pt,inner sep=0pt] at ( .98,0) {$-p$};

  \draw (-.54,0) .. controls (-.31,.48) and (.31,.48) .. (.54,0);
  \draw ( .54,0) .. controls (.31,-.48) and (-.31,-.48) .. (-.54,0);
  \node[above,inner sep=1pt] at (0,.36) {$q+p$};
  \node[below,inner sep=1pt] at (-.30,-.30) {$q$};

  \fill (-.54,0) circle (1.5pt);
  \fill ( .54,0) circle (1.5pt);
  \node[inner sep=0pt,fill=white] at (0,-.36) {$\otimes$};
\end{tikzpicture}
-\frac{1}{2}\,
\begin{tikzpicture}[x=1cm,y=1cm,baseline={([yshift=-.5ex]axis)},
                    line width=.65pt, every node/.style={font=\scriptsize}]
  \coordinate (axis) at (0,0);
  \draw[momentum=.41] (-.86,0) -- (0,0);
  \draw[momentum=.41] ( .86,0) -- (0,0);
  \node[below=3pt,inner sep=0pt] at (-.61,0) {$p$};
  \node[below=3pt,inner sep=0pt] at ( .61,0) {$-p$};

  \draw (0,0) .. controls (-.60,.23) and (-.42,.77) .. (0,.77)
              .. controls ( .42,.77) and ( .60,.23) .. (0,0);
  \node[right,inner sep=1pt] at (.36,.49) {$q$};

  \fill (0,0) circle (1.5pt);
  \node[inner sep=0pt,fill=white] at (0,.77) {$\otimes$};
\end{tikzpicture},
\end{equation}
where internal lines denote regulated propagators, arrows indicate momentum flow, and a black dot with $n$ attached lines denotes an $n$-point vertex. The cross marks the insertion $k\,\partial_k R_k(q^2)$.

The full, often called \emph{ansatz}, prescription insert the ansatz for the effective action in the expression of the flow of vertices and retains all products of the truncated vertices before projecting in the external momenta. An early application is the $O(N)$ flow of von Gersdorff and Wetterich~\cite{Gersdorff2001}. Canet \textit{et al.} used this prescription with a field expansion for Ising at fourth order. P\'eli later studied its field-expansion convergence for $O(N)$ models~\cite{Canet2003,Peli2021}. 

The strict prescription takes even further the notion of Taylor expanding contribution to the flows to a given order and at order $s$, it truncates each product of vertices to total momentum degree $s$, counting both external and loop momenta, before projecting the flow onto the external momenta. This prescription was used for the sixth-order Ising calculation of Balog \textit{et al.} and for the fourth-order $O(N)$ studies of critical exponents and amplitude ratios in past works~\cite{Balog2019,DePolsi2020,DePolsi2021}. 

The coefficient of $p^2$ in the two-point vertex at a uniform field $\bar\phi$ is $Z_k(\bar\phi)$. To find its flow with the DE, we extract the coefficient of $p^2$ from the two-point flow. The diagram below isolates one contribution, with two three-point vertices joined in a loop. The external momentum is $p$ and the loop momentum $q$ is integrated over. 
\par\nopagebreak\smallskip
{\centering
\begin{tikzpicture}[x=1cm,y=1cm,line width=.65pt,
                     every node/.style={font=\small,inner sep=1.3pt}]
  \draw[momentum=.43] (-2.15,0) -- (-1.06,0);
  \draw[momentum=.43] ( 2.15,0) -- ( 1.06,0);
  \node[above=2pt] at (-1.76,0) {$p$};
  \node[above=2pt] at ( 1.76,0) {$-p$};
  \draw[momentum=.52] (-1.06,0) .. controls (-.64,.76) and (.64,.76) .. (1.06,0);
  \draw[momentum=.68] (1.06,0) .. controls (.64,-.76) and (-.64,-.76) .. (-1.06,0);
  \node[above] at (0,.60) {$q+p$};
  \node[below] at (-.47,-.55) {$q$};
  \fill (-1.06,0) circle (1.9pt);
  \fill (1.06,0) circle (1.9pt);
  \draw[fill=white] (0,-.57) circle (.078);
  \draw (-.054,-.624) -- (.054,-.516) (-.054,-.516) -- (.054,-.624);
\end{tikzpicture}
\par}
\nobreak\smallskip
On a generic uniform background, the two vertices give the same factor. With primes denoting derivatives with respect to $\phi$ evaluated at $\bar\phi$, their product reads
\begin{equation}\label{eq:stric-full-distinction}
    \begin{split}
        &\bigl[U_k'''+Z_k'(p^2+p\cdot q+q^2)\bigr]^2\\ &\quad=\underbrace{(U_k''')^2 +2U_k'''Z_k'(p^2+p\cdot q+q^2)}_{\text{strict and full}}\\ &\qquad+\underbrace{(Z_k')^2(p^2+p\cdot q+q^2)^2}_{\text{full only}}. 
    \end{split}
\end{equation}
Inspecting Eq.~\eqref{eq:stric-full-distinction} one sees that the last term has total momentum degree four, so the strict prescription discards it. It contains $2(Z_k')^2 p^2 q^2$, which is quadratic in the external momentum and can therefore contribute to the flow of $Z_k$ in the full prescription. It also contains $(Z_k')^2 q^4$ which also contributes to the full prescription once the propagator $G(q+p)$ is expanded around momentum $p=0$.

A direct comparison at second order in the XY model found similar exponents from the two prescriptions~\cite{Chlebicki2022}. Sixth order poses a sharper test since many more products can survive the full projection.

Here we hold the field representation and the operator basis fixed and vary only the treatment of those products. To our knowledge this is the first field-dependent calculation with the full sixth-order flow for the three-dimensional Ising universality class. Our starting point is the strict sixth-order study of Ref.~\cite{Balog2019}, which reported $\nu$ and $\eta$. An error in the stability matrix affected the DE6 estimates of $\nu$ reported in that work. The authors have corrected those estimates and will report the revised values in a forthcoming erratum~\cite{Balog2019Erratum}. Our strict estimates differ slightly from the corrected values for the following reason. The two calculations express the same DE6 ansatz in different operator bases. The full prescription gives the same exponents in either basis, whereas the strict projection at finite order can depend on the choice of basis (Sec.~\ref{sec:operator-basis}). We remark that, preliminary sixth-order results for $\omega$ were also presented at ERG~2016~conference~\cite{Balog2016}. We determine $\omega$ alongside $\nu$ and $\eta$ under both prescriptions. By multiplying the difference of the projected flows by a continuous parameter $\gamma$, we can ask whether agreement of the two prescriptions persists between them. We also compare the computational cost of constructing and solving strict and full DE equations.

This paper is organized as follows. Section~\ref{sec:flow} covers the FRG basics and defines the projections. In Section~\ref{sec:results} we present the results comparing the orders and regulators. We also describe the interpolation and set out the computational comparison. Section~\ref{sec:conclusions} discusses the implications of these results for the accuracy and computational cost of the two projections.

\section{Functional flow and derivative expansion}\label{sec:flow}

\subsection{The regulated flow and its scaling operators}

We consider one real scalar field in $d=3$ with a $\mathbb Z_2$-invariant microscopic hamiltonian $H$. In addition to the source $J(x)$ for the field, we introduce a spatially uniform source $K$ for an even scalar operator $\mathcal O(x)$. We adopt the convention
\begin{equation}
    e^{W_k[J,K]}=\int\!\mathcal D\varphi\,\exp\!\Bigl[-H[\varphi]-\Delta H_k[\varphi]+\int_x\bigl(J\varphi-K\mathcal O\bigr)\Bigr],
\end{equation}
where \footnote{We use the notation $\int_x=\int d^d x$ and $\int_q=\int d^d q/(2\pi)^d$.}
\begin{equation}
    \Delta H_k=\tfrac12\int_q\varphi(-q)R_k(q^2)\varphi(q),
\end{equation}
is a regulating term which and the functions $R_k$ is has the following structure:
\begin{equation}
    R_k(q^2)=\alpha Z_k k^2 r(y),\qquad y=q^2/k^2,
\end{equation}
where the regulating function $r(y)$ fall off at large $y$ and $r(0)=1$. The regulating function $r(y)$ is an auxiliary function such that it gives soft modes (low momenta compared to the reference scale $k$) a gap and the limit $k\to0$ removes the regulating term $\Delta H_k[\varphi]$ recovering the original system. It proves useful to perform a modified Legendre transform with respect to $J$ defined by
\begin{equation}
    \Gamma_k[\phi,K]=\int_x J\phi-W_k[J,K]-\Delta H_k[\phi],
\end{equation}
with $\phi(x)=\delta W_k/\delta J(x)$. Holding $K$ fixed yields the usual Wetterich--Morris--Ellwanger equation~\cite{Wetterich1993,Morris1994,Ellwanger1993},
\begin{equation}
    \partial_t\Gamma_k=\tfrac12\operatorname{Tr}[(\partial_t R_k)G_k],
 \qquad G_k=(\Gamma_k^{(2,0)}+R_k)^{-1}.
 \label{eq:flow-wm}
\end{equation}
Here $t=\ln(k/\Lambda)$ is the RG \textit{time}. The first and second superscripts denote derivatives with respect to $\phi$ and $K$, respectively. The time derivative of the regulating function is such that it falls at large momentum $y=q/k$, so the trace is sensitive to momenta of order $k$ and below with the precise range depending on the regulating function. This means that when lowering the scale $k$ from the microscopic scale $\Lambda$ to the macroscopic regime $k=0$, at a generic scale $k$ faster modes (i.e. $q\gtrapprox k$) are already integrated and their contribution is already accounted for in $\Gamma_k$ and no longer play a role in the flow equation~\eqref{eq:flow-wm} for smaller scales.

We locate the critical fixed point by solving the dimensionless and renormalized form of Eq.~\eqref{eq:flow-wm}. To this end, we introduce dimensionless variables 
\begin{equation}
    \tilde x=kx, \qquad \tilde\phi=(Z_k)^{1/2}k^{(2-d)/2}\phi
\end{equation}
where the running anomalous dimension and the running field dimension are defined from the field renormalization function $Z_k$ as:
\begin{equation}
    \eta_k=-\partial_t\ln Z_k, \qquad D_{\phi,k}=(d-2+\eta_k)/2.
\end{equation}
For a scaling operator with dimension $\Delta$ inserted through the source $K$, we write the dimensionless variable $\tilde K=k^{\Delta-d}K$. At fixed dimensionless arguments the flow then reads
\begin{equation}
    \begin{split}
        \partial_t\widetilde\Gamma_k={}&\int_{\tilde x}\frac{\delta\widetilde\Gamma_k}{\delta\tilde\phi} (\tilde x\cdot\tilde\nabla+D_{\phi,k})\tilde\phi\\
        &+(d-\Delta)\tilde K\,\partial_{\tilde K}\widetilde\Gamma_k
       +\tfrac12\operatorname{Tr}[\alpha\dot r\widetilde G_k],\label{eq:flow-dimless}
    \end{split}
\end{equation}
with
\begin{equation}
    \widetilde G_k={}(\widetilde\Gamma_k^{(2)}+r)^{-1},
\end{equation}
and
\begin{equation}
    \dot r(y)={}(2-\eta_k)r(y)-2y r'(y).
\end{equation}
Here $\dot r$ denotes the dimensionless image of the time derivative $\partial_t R_k(q^2)$ at fixed physical momentum (this is fixed $q$, not fixed $y=q^2/k^2$). Putting $\partial_t\widetilde\Gamma_k=0$ in Eq.~\eqref{eq:flow-dimless} yields the fixed point equation. It is worth emphasizing that it is also the modified Ward identity for dilatations in the presence of the regulator and the source $K$~\cite{DePolsi2020,Composite2024}. The trace term accounts for the variation of the cutoff under the dilatation~\cite{DePolsi2020,Composite2024}.

At first order in the uniform source, $\mathcal V=\partial_{\tilde K}\widetilde\Gamma_*|_{\tilde K=0}$ inserts the spatial integral of a scalar operator. All terms containing derivatives of its source vanish. Equivalently, $\mathcal V$ is an eigenperturbation of the source-free dimensionless flow. A perturbation $c\,e^{\lambda t}\mathcal V$ has $\lambda=\Delta-d$ with our convention for $t$. In the even scalar sector, the leading thermal perturbation and the leading physical irrelevant perturbation are related to critical exponents $\nu$ and $\omega$ through
\begin{equation}
 \lambda_{1}=-1/\nu,\qquad
 \lambda_{2}=\omega,\qquad
 \eta=2\Delta_{\phi}-(d-2),
 \label{eq:flow-exponents}
\end{equation}
where we also included the critical exponent $\eta$ and its relation to the scaling dimension of the leading odd perturbation $\Delta_\phi$. The additive constant of the potential describes the identity operator and is excluded from the thermal spectrum~\cite{Composite2024}.

\subsection{Operator basis and projection}\label{sec:operator-basis}

In a field theory with a mass gap \(M_{\text{gap}} > 0\), the Källén–Lehmann spectral representation \cite{Kallen1952,Lehmann1954} guarantees that the exact two-point correlation function is analytic in the complex $p^2$ plane inside the disk $\vert{}p^2\vert{} < M_{\text{gap}}^2$, allowing a convergent Taylor expansion around zero momentum ($p^2=0$). At finite $k$ the theory behaves as a massive theory and, consequently, the infrared gap in a constant background field allows vertices to be expanded in small external momenta. Although typically not discussed, this sits at the heart of the DE \cite{Balog2019}. The DE retains all independent rotational scalars through a specified number of derivatives and keeps their field dependence as functions forming a basis for a given order. Integration by parts permits several equivalent choices of basis~\cite{Balog2019}. We give the basis used in our equations and to ease notation, we introduce the following field structures:
\begin{equation}
    \begin{split}
        \rho=\phi^2&/2,\quad v_i=\partial_i\phi,\quad H_{ij}=\partial_i\partial_j\phi,\\
        T_{ijk}&=\partial_i\partial_j\partial_k\phi,\quad
        h=v_i H_{ij}v_j,
    \end{split}
\end{equation}
for simplicity, where repeated spatial indices are summed. Suppressing the scale index $k$, the DE6 ansatz at $K=0$ is
\begin{equation}
    \begin{split}
        \Gamma[\phi,0]=\int_x\!\Bigl[&U(\rho)+\tfrac12 Z(\rho)v^2
       +\tfrac12\sum_{j=a}^{c}W_j(\rho)\mathcal W_j\\
       &+\tfrac12\sum_{j=a}^{h}X_j(\rho)\mathcal X_j\Bigr].
    \end{split} \label{eq:flow-ansatz}
\end{equation}
With this notation, the 3 fourth-order and 8 sixth-order structures are
\begin{equation}
    \begin{aligned}
        \mathcal W_a &= H\!:\!H,              &\mathcal W_b &= \phi h,\\
        \mathcal W_c &= (v^2)^2,\\[2pt]
        \mathcal X_a &= T\!:\!T,              &\mathcal X_b &= \phi T_{ijk}v_iH_{jk},\\
        \mathcal X_c &= \phi\operatorname{tr}(H^3), &\mathcal X_d &= T_{ijk}v_iv_jv_k,\\
        \mathcal X_e &= v_i(H^2)_{ij}v_j,    &\mathcal X_f &= (H\!:\!H)v^2,\\
        \mathcal X_g &= \phi h v^2,          &\mathcal X_h &= (v^2)^3,
 \end{aligned}
 \label{eq:flow-basis}
\end{equation}
where the colon denotes complete index contraction of two tensors. The local potential approximation (LPA) is the leading order (LO) of the DE and evolves $U$ with a fixed canonical kinetic term and enforces $\eta=0$. The next-to leading order (NLO) is referred as DE2 or second-order, $O(\partial^2)$, promotes $Z$ to a running function, the next-to-next-to leading order (NNLO) referred as DE4 or fourth-order, $O(\partial^4)$, adds the three $W_j$, and finally the next-to-next-to-next-to leading order (NNNLO) is the DE6 or sixth-order $O(\partial^6)$ evolves thirteen functions in total with the addition of the eight $X_j$ functions.

The basis in Eq.~\eqref{eq:flow-basis} and the one used in Ref.~\cite{Balog2019} are related by integration by parts. This transformation mixes coupling functions with field derivatives of other couplings, so transforming their flows also differentiates loop propagators. For example, at fixed regulator, $\partial_\phi G_k=-G_k^2\,\partial_\phi\Gamma_k^{(2)}$. The added vertex factor can raise the total momentum degree of a product above six. Such a product can therefore occur when a strict flow is transformed even though a direct strict projection in the new basis discards it. The full flow retains these products and transforms consistently between the two representations. This basis dependence explains the differences between our strict exponents reported below and those of the corrected calculation~\cite{Balog2019Erratum}.

At linear order in a constant $K$ each function in Eq.~\eqref{eq:flow-ansatz} acquires a partner, $F(\rho)\mapsto F_0(\rho)+K F_1(\rho)$. Throughout this work, we refer to functions $F_0$ as the \textit{background functions} since these are obtained from Eq.~\eqref{eq:flow-dimless} independently of $F_1$ functions due to a triangular structure of Eq.~\eqref{eq:flow-dimless} which ensures that $\Gamma_k^{(n,m)}$ does not depend on any $\Gamma_k^{(n',m')}$ if $m'>m$. Functions $F_1$ are associated to the perturbation or composite operator.

The uniform-field flow gives the potential. The two-point vertex about a uniform background $\bar\phi$ has coefficients $Z,W_a,X_a$ at orders $p^2,p^4,p^6$, respectively, and a constant term $\partial_{\bar\phi}^2 U(\bar\phi^2/2)$. For the other functions we differentiate Eq.~\eqref{eq:flow-wm} with respect to the field, impose $p_n=-\sum_{i<n}p_i$, and match coefficients of the invariants
\begin{equation}\label{eq:momentum-scalars}
    s_{ij}=p_i\cdot p_j
\end{equation}
at zero external momentum. The three-point vertex determines $W_b,X_b,X_c$, the four-point vertex determines $W_c,X_d,X_e,X_f$, and the five- and six-point vertices determine $X_g$ and $X_h$, respectively. For example, with $[m]$ denoting the coefficient of the monomial $m$, the part proportional to $s_{11}s_{22}s_{33}=p_1^2p_2^2p_3^2$ of $\Gamma^{(4)}$ is $[s_{11}s_{22}s_{33}]\Gamma^{(4)}$ and  one can show that $X_d=\tfrac13[s_{11}s_{22}s_{33}]\Gamma^{(4)}$ in this basis. Applying the same projectors to the vertex flows and taking the angular average produces radial integrals for each beta functional.

For example, in dimensionless variables the constant-field projection of the DE6 flow takes the form
\begin{equation}
    \begin{split}
        \partial_t u={}&-d u+(d-2+\eta)\tilde\rho u' +\tfrac12\int_{\tilde q}\frac{\alpha\dot r(y)}{P(y;\tilde\rho)},\label{eq:potential-flow}\\
        P(y;\tilde\rho)={}&u'+2\tilde\rho u''+z y+w_a y^2+x_a y^3+\alpha r(y),
    \end{split}
\end{equation}
where $\tilde q=q/k$, $y=\tilde q^2$, and primes here denote $\tilde\rho$ derivatives. The numerical system evolves the field derivative of this equation. For the kinetic functions the momentum projections bring in products of vertices, and it is in these products that the two prescriptions differ.

\subsection{Strict and full projections}

Both prescriptions start from Eq.~\eqref{eq:flow-ansatz} at the same working order $O(\partial^s)$. In the full prescription, products of the vertex polynomials enter the loop intact before expanding in external momenta. In the strict prescription their terms are retained through total momentum degree $s$, counting internal and external momenta carried by the  vertices~\cite{Balog2019,DePolsi2020}. For instance, at DE4 a pair of three-point vertices generates terms of degrees six and eight. Their loop-momentum factors can give contributions to the projected flow even at external order four. The full prescription includes these contributions, whereas the strict prescription discards them. In both cases the regularized propagator at zero external momentum is the inverse of the truncated two-point function plus $R_k$ at the loop momentum. In the strict version, it is only after this truncation is performed that the projection onto the external momentum is implemented via expanding propagators around zero external momenta.

Let ${\mathbf F=(U,Z,W_a,W_b,W_c,X_a,\dots,X_h)}$ collect the running functions. At common $\mathbf F$ and regulator and for $0\leq\gamma\leq1$ we define
\begin{equation}
 \boldsymbol\beta_\gamma[\mathbf F,\alpha]
     =(1-\gamma)\boldsymbol\beta_{\rm strict}[\mathbf F,\alpha]+\gamma \boldsymbol\beta_{\rm full}[\mathbf F,\alpha].
 \label{eq:flow-gamma}
\end{equation}
For each $\gamma$ we solve $\boldsymbol\beta_\gamma=0$ with a common field-normalization prescription, $z_*(\tilde\rho_{\rm ref})=1$ where ${z=Z/Z_k^{\rm ref}}$, and obtain the exponents from the corresponding fixed point and its linearized flow. The two endpoints $\gamma=0$ and $\gamma=1$ recover the original prescriptions. The interpolation is linear in the flow functionals at given arguments. However, the fixed-point functions, their eigenvalues and the locations of reduced regulator-sensitivity or PMS may each vary nonlinearly with $\gamma$.

We emphasize that, when working out the expression for the perturbations in the strict implementation, it is important, for consistency, to perturb the strict equations instead of applying the strict truncation to the flow equation of $\Gamma_k^{(n,1)}$ or its modified dilatation Ward identity. The reason for this should be clear.  The flow $\partial_t\Gamma_k^{(n,1)}$ has structures in product of vertices which originate from perturbations of the propagators in the flow of $\partial_t\Gamma_k^{(n,0)}$. If one is to truncate with the strict procedure the flow of $\partial_t\Gamma_k^{(n,1)}$ directly, the obtained equations would not coincide with those of perturbing the strict flow of $\partial_t\Gamma_k^{(n,0)}$.

\section{Results}\label{sec:results}

In this work, we compare the three-dimensional Wilson--Fisher fixed point at LPA, DE2, DE4 and DE6 and with different truncations. All perturbation spectra reported here are computed with $\eta$ held at its fixed-point value when linearizing the flow. Therefore, we determine the eigenperturbations in a renormalization scheme where the anomalous dimension is held at its fixed-point value, $\eta_k=\eta_*$. This choice is admissible in the vicinity of the fixed point and has been used in DE calculations \cite{MorrisDE1994}. In this scheme, the eigenperturbation equation coincides with dilation Ward identity for an integrated composite operator of scaling dimension $\Delta_\mathcal{O}$, with eigenvalue $\lambda_\mathcal{O}=\Delta_\mathcal{O}-d$ \cite{Composite2024}. The value of $\eta$ itself is determined separately from each fixed-point solution for the background functions. We use this same convention for the strict and full truncations and for every intermediate $\gamma$, see Eq.~\eqref{eq:flow-gamma}.

We work with the following three one-parameter regulator families 
\begin{equation}
 \begin{aligned}
 r^{E}(y)&=e^{-y},\\
 r^{W}(y)&= y/(e^y-1),\\
 r^{\Theta_n}(y)&=(1-y)^n\Theta(1-y),
 \end{aligned}
 \label{eq:reg}
\end{equation}
where $y=q^2/k^2$ and $R_k=\alpha Z_kk^2r(y)$. In the upcoming figures and tables, we refer to exponential as $E$ and to Wetterich as $W$. For the compactly supported family we use $n=8$ throughout~\cite{Litim2001,Balog2019} referred as $\Theta_8$. Fixing the regulator shape across orders separates changes in the truncation from changes in the cutoff family.

We first compare the strict and full exponents order by order for all three regulators and give the DE6 estimates with their uncertainties. We next examine the interpolation between prescriptions for the exponents, fixed point solutions and their eigenperturbations. Finally, we digress about the comparison of the computational cost between the two prescriptions.

\subsection{Regulator and derivative-order dependence}

We first present and compare in Table~\ref{tab:orders} the strict and full predictions at each derivative order and for each regulator. We normally select the regulator parameter $\alpha$ separately for each exponent using the principle of minimal sensitivity (PMS). For DE6 $\omega$, a weakly varying part of the curve also permits an extended-PMS selection~\cite{DePolsi2020} which implies a non-vanishing minimization on the regulator dependence. At LPA the two prescriptions give the same potential flow and $\eta=0$ by construction.

We recall that the reported numbers corresponding to the strict version at DE6 do not coincide exactly those of Ref.~\cite{Balog2019Erratum} due to the fact that the strict prescription depends on the basis of operators chosen for expressing the ansatz, although this variation is of the same order of the difference reported here between strict and full DE implementations.

\articlewidestart
\noindent\begin{minipage}{\linewidth}
\begin{articlecaption}{table}
\caption{Critical exponents of the three-dimensional Ising universality class at successive orders of the derivative expansion. The second line of each entry gives the regulator parameter $\alpha$ on the sampled grid. Ordinary PMS points are extrema of the corresponding exponent. A superscript $*$ marks extended PMS in a region of weak $\alpha$ dependence~\cite{DePolsi2020}. In LPA the two prescriptions coincide and $\eta=0$ for all $\alpha$. The bootstrap row gives $\eta$ and $\nu$ from Ref.~\cite{Chang2025} and $\omega$ from Ref.~\cite{Simmons2017}. Parentheses give the uncertainties in the last quoted digits.}
\label{tab:orders}
\begin{ruledtabular}
\begin{tabular}{llccc@{\hspace{2em}}ccc}
 & & \multicolumn{3}{c}{Strict} & \multicolumn{3}{c}{Full} \\
\cline{3-5}\cline{6-8}
Order & Regulator & $\eta$ & $\nu$ & $\omega$ & $\eta$ & $\nu$ & $\omega$ \\ \hline
LPA & $E$ & 0 & 0.651034 & 0.653337 & 0 & 0.651034 & 0.653337 \\[-2pt]
 &  &  & {\scriptsize$\alpha=4.6659$} & {\scriptsize$\alpha=5.0876$} &  & {\scriptsize$\alpha=4.6659$} & {\scriptsize$\alpha=5.0876$} \\[2pt]
 & $W$ & 0 & 0.650595 & 0.654135 & 0 & 0.650595 & 0.654135 \\[-2pt]
 &  &  & {\scriptsize$\alpha=6.0159$} & {\scriptsize$\alpha=6.517$} &  & {\scriptsize$\alpha=6.0159$} & {\scriptsize$\alpha=6.517$} \\[2pt]
 & $\Theta_8$ & 0 & 0.650556 & 0.654261 & 0 & 0.650556 & 0.654261 \\[-2pt]
 &  &  & {\scriptsize$\alpha=0.43977$} & {\scriptsize$\alpha=0.4651$} &  & {\scriptsize$\alpha=0.43977$} & {\scriptsize$\alpha=0.4651$} \\[2pt]
\hline
DE2 & $E$ & 0.045508 & 0.627522 & 0.871176 & 0.044773 & 0.627962 & 0.848276 \\[-2pt]
 &  & {\scriptsize$\alpha=1.2755$} & {\scriptsize$\alpha=1.3428$} & {\scriptsize$\alpha=2.62936$} & {\scriptsize$\alpha=1.2818$} & {\scriptsize$\alpha=1.3051$} & {\scriptsize$\alpha=1.37063$} \\[2pt]
 & $W$ & 0.045003 & 0.627796 & 0.870762 & 0.044263 & 0.628223 & 0.847994 \\[-2pt]
 &  & {\scriptsize$\alpha=2.0553$} & {\scriptsize$\alpha=2.1638$} & {\scriptsize$\alpha=3.95565$} & {\scriptsize$\alpha=2.0648$} & {\scriptsize$\alpha=2.1155$} & {\scriptsize$\alpha=2.25601$} \\[2pt]
 & $\Theta_8$ & 0.045092 & 0.627754 & 0.870641 & 0.044353 & 0.628181 & 0.847993 \\[-2pt]
 &  & {\scriptsize$\alpha=0.1428$} & {\scriptsize$\alpha=0.15043$} & {\scriptsize$\alpha=0.277307$} & {\scriptsize$\alpha=0.14332$} & {\scriptsize$\alpha=0.14663$} & {\scriptsize$\alpha=0.15893$} \\[2pt]
\hline
DE4 & $E$ & 0.033473 & 0.630608 & 0.828148 & 0.033551 & 0.630610 & 0.826291 \\[-2pt]
 &  & {\scriptsize$\alpha=0.78126$} & {\scriptsize$\alpha=0.825599$} & {\scriptsize$\alpha=0.57441$} & {\scriptsize$\alpha=0.78606$} & {\scriptsize$\alpha=0.83271$} & {\scriptsize$\alpha=1.894038$} \\[2pt]
 & $W$ & 0.034455 & 0.630290 & 0.827880 & 0.034556 & 0.630277 & 0.826458 \\[-2pt]
 &  & {\scriptsize$\alpha=1.40716$} & {\scriptsize$\alpha=1.52349$} & {\scriptsize$\alpha=1.045871$} & {\scriptsize$\alpha=1.414372$} & {\scriptsize$\alpha=1.534199$} & {\scriptsize$\alpha=2.750644$} \\[2pt]
 & $\Theta_8$ & 0.034172 & 0.630392 & 0.827813 & 0.034266 & 0.630384 & 0.826627 \\[-2pt]
 &  & {\scriptsize$\alpha=0.093069$} & {\scriptsize$\alpha=0.099702$} & {\scriptsize$\alpha=0.06601$} & {\scriptsize$\alpha=0.093593$} & {\scriptsize$\alpha=0.10051$} & {\scriptsize$\alpha=0.1969$} \\[2pt]
\hline
DE6 & $E$ & 0.036486 & 0.630274 & 0.839957 & 0.036569 & 0.630251 & 0.831719 \\[-2pt]
 &  & {\scriptsize$\alpha=0.58065$} & {\scriptsize$\alpha=0.6191$} & {\scriptsize$\alpha=0.4378$} & {\scriptsize$\alpha=0.5849$} & {\scriptsize$\alpha=0.6225$} & {\scriptsize$\alpha=0.97418^{*}$} \\[2pt]
 & $W$ & 0.035813 & 0.630376 & 0.835364 & 0.035787 & 0.630401 & 0.831884 \\[-2pt]
 &  & {\scriptsize$\alpha=1.1448$} & {\scriptsize$\alpha=1.237$} & {\scriptsize$\alpha=0.848$} & {\scriptsize$\alpha=1.15197$} & {\scriptsize$\alpha=1.2406$} & {\scriptsize$\alpha=1.62633^{*}$} \\[2pt]
 & $\Theta_8$ & 0.036107 & 0.630290 & 0.837108 & 0.036124 & 0.630293 & 0.831736 \\[-2pt]
 &  & {\scriptsize$\alpha=0.07224$} & {\scriptsize$\alpha=0.0772$} & {\scriptsize$\alpha=0.05246$} & {\scriptsize$\alpha=0.07275$} & {\scriptsize$\alpha=0.0776$} & {\scriptsize$\alpha=0.112627^{*}$} \\[2pt]
\hline
\multicolumn{2}{l}{Bootstrap} & \multicolumn{6}{c}{$\eta=0.036297612(48) \qquad \nu=0.62997097(12) \qquad \omega=0.82968(23)$} \\
\end{tabular}
\end{ruledtabular}
\end{articlecaption}
\end{minipage}
\articlewideend

For the full prescription, the change in agreement with the bootstrap reference between DE4 and DE6 depends on the observable and regulator.

For critical exponent $\nu$ with the full implementation of the DE, the absolute discrepancy from the bootstrap central value changes from $3.1\times10^{-4}$ to $4.3\times10^{-4}$ for Wetterich, $6.4\times10^{-4}$ to $2.8\times10^{-4}$ for the exponential regulator, $4.1\times10^{-4}$ to $3.2\times10^{-4}$ for $\Theta_8$ on passing from DE4 to DE6. Thus the available data do not show a uniform improvement of $\nu$ across regulator families. Nevertheless, there is an overall improvement although quantitatively it is smaller than at previous orders. In contrast, the full prescription yields values of $\eta$ and $\omega$ at PMS or extended-PMS at an inflection point (in the case of $\omega$) which move closer to their bootstrap references when going from DE4 to DE6 for all three regulators.

The predicted critical exponents stemming from this work with their associated error bars are presented in Table~\ref{tab:benchmark}, where we compare with reported results in the literature for different methods. We also present results for critical exponent $\omega$ with the strict implementation of the DE6 which were not available in the previous implementation~\cite{Balog2019}.

\articlewidestart
\noindent\begin{minipage}{\linewidth}
\begin{articlecaption}{figure}
\centering
\includegraphics[width=\linewidth]{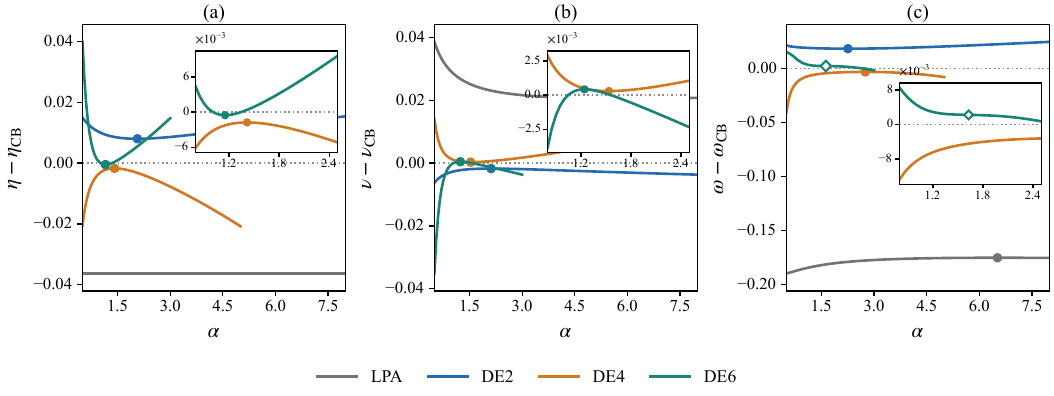}
\caption{Full-projection Wetterich results for LPA, DE2, DE4 and DE6, with fixed-$\eta$ perturbations. Panels show the differences of $\eta$, $\nu$ and $\omega$ from the bootstrap central values used in Table~\ref{tab:orders}; the horizontal line is zero. Circles mark the full Wetterich entries of Table~\ref{tab:orders}, except for the extended PMS for $\omega$ at DE6 signaled with a diamond. The insets compare DE4 and DE6 near the optimized region.}
\label{fig:orders}
\end{articlecaption}
\end{minipage}
\articlewideend

To appreciate the whole picture of the DE at successive orders we show in Figure~\ref{fig:orders} the full Wetterich curves, including LPA, on the scale of their discrepancies from the bootstrap values. The insets resolve the DE4--DE6 separation, which is much smaller than the LPA offset. Each curve stops at the largest value of $\alpha$ actually computed for that order. The comparison distinguishes the accuracy of an optimized value from its variation away from the full Wetterich PMS values in Table~\ref{tab:orders}: a small optimized discrepancy need not imply weak regulator dependence over the whole scan. Moreover, the increase in the steepness in the dependence of critical exponents on $\alpha$ with the order is consistent with the one reported in Ref.~\cite{Balog2019} even for the full version of the DE.

\begin{figure}[t]
  \centering
  \includegraphics[width=\columnwidth]{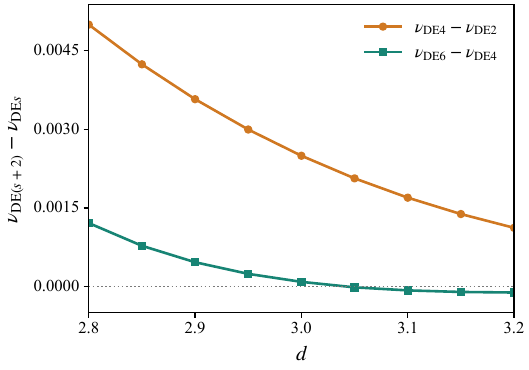}
  \caption{Differences between successive estimates of $\nu$ for the strict flow with the Wetterich regulator. At each dimension, each   order is evaluated at its own PMS for $\nu$, with $\eta$ held fixed in the perturbation equations.}
  \label{fig:nu-dimension}
\end{figure}

For $\nu$, a small shift between successive orders can arise when their predictions cross as a parameter varies~\cite{DePolsi2020}. Since our calculation is restricted to $N=1$, we tested this possibility by varying the spatial dimension $d$~\footnote{We focus on the neighborhood of $d=3$. A systematic study over $2<d<4$ would require a separate treatment of the regions near $d=2$ and $d=4$ and lies beyond the scope of this work.}. Figure~\ref{fig:nu-dimension} shows the order-to-order shifts for the strict prescription with the Wetterich regulator. Over $2.8\leq d\leq 3.2$, the difference $\nu_{\mathrm{DE4}}-\nu_{\mathrm{DE2}}$ remains positive, whereas $\nu_{\mathrm{DE6}}-\nu_{\mathrm{DE4}}$ changes sign between $d=3.00$ and $d=3.05$. At $d=2.90$, the absolute DE4--DE6 separation is already about 5.2 times its value at $d=3$. The nearby crossing thus makes the shift at $d=3$ unusually small and limits its usefulness as a measure of the truncation uncertainty. Although the possibility of an optimal derivative order has been raised in Ref.~\cite{Morris2026} for the types of regulators considered in this work, our results do not indication that DE6 is this optimal order for the observables studied here.

Table~\ref{tab:benchmark} summarizes our strict and full estimates at DE4 and DE6. For all three exponents, we use the conservative central estimate of Ref.~\cite{DePolsi2020} and include the sensitivity to the prescription as an additional source of uncertainty. Let $P$ denote the prescription being estimated and $r$ the regulator family. For a given exponent $Q$ at order $s$, let $\alpha_{s,r}^{P}$ be the regulator overall scale selected for that entry in Table~\ref{tab:orders}. The smallest and largest of the three values $Q_{s,r}^{P}(\alpha_{s,r}^{P})$ are denoted by $Q_s^{P,\min}$ and $Q_s^{P,\max}$. Their midpoint gives the central estimate. To measure the prescription dependence, we evaluate both prescriptions at $\alpha_{s,r}^{P}$ for each family and take the largest absolute difference. With $\mathcal R=\{E,W,\Theta_8\}$, we obtain
\begin{equation}
\begin{aligned}
  \bar Q_s^{P}
    &= \tfrac12\bigl(Q_s^{P,\max}+Q_s^{P,\min}\bigr),\\
  \delta_{s,P}^{\mathrm{pres}}Q
    &= \max_{r\in\mathcal R}
       \left|Q_{s,r}^{\mathrm{strict}}(\alpha_{s,r}^{P})
            -Q_{s,r}^{\mathrm{full}}(\alpha_{s,r}^{P})\right|,\\
  \Delta_{s,P}^{(0)}Q
    &= Q_s^{P,\max}-Q_s^{P,\min}
       +\tfrac14\left|\bar Q_s^{P}-\bar Q_{s-2}^{P}\right|
       +\delta_{s,P}^{\mathrm{pres}}Q .
\end{aligned}
\label{eq:conservative-de-error}
\end{equation}

We use Eq.~\eqref{eq:conservative-de-error} for $\eta$ at DE2, DE4 and DE6, and for $\nu$ at DE2 and DE4. In view of the crossing in Fig.~\ref{fig:nu-dimension}, we retain the DE6 central value of $\nu$ for each prescription and assign it the total DE4 uncertainty, $\Delta_{6,P}\nu=\Delta_{4,P}\nu$.

For $\omega$, the lower bound of one quarter of the preceding-order uncertainty~\cite{DePolsi2020}, which was used as a conservative error when the error estimate in Eq.~\eqref{eq:conservative-de-error} was too small, sets the error bars for full DE4 and full DE6. Extended-PMS gives $\omega=0.8318(46)$ for the full prescription. For the strict prescription, we obtain $\omega=0.838(10)$ at the PMS of $\omega$ and $\omega=0.8346(51)$ at the PMS of $\nu$. For the latter estimate, we evaluate both prescriptions at the strict PMS $\alpha$-values of $\nu$ for each regulator and use the strict DE4 estimate of $\omega$ to compute the order-to-order shift. We return to the motivation for this choice when discussing the interpolation between prescriptions.

\articlewidestart
\noindent\begin{minipage}{\linewidth}
\begin{articlecaption}{table}
\caption{Critical exponents of the three-dimensional Ising universality
class. Parentheses give uncertainties in the final digits. For $\nu$,
each DE6 estimate uses the DE4 uncertainty of the same prescription.
For $\omega$, $^{*}$ denotes extended PMS for all three regulators and
$^{\dagger}$ denotes evaluation at the strict PMS of $\nu$.}
\label{tab:benchmark}
\begin{ruledtabular}
\begin{tabular}{l c c c}
Method & $\eta$ & $\nu$ & $\omega$ \\ \hline
Full DE4 (this work)
  & 0.0341(37) & 0.63044(93) & 0.826(18) \\
Strict DE4 (this work)
  & 0.0340(39) & 0.6304(10) & 0.828(19) \\
Full DE6 (this work)
  & 0.0362(14) & 0.63033(93) & $0.8318(46)^{*}$ \\
Strict DE6 (this work)
  & 0.0361(13) & 0.6303(10) & 0.838(10) \\
  & --- & --- & $0.8346(51)^{\dagger}$ \\
\hline
Fixed-$d$ resummation~\cite{Guida1998}
  & 0.0335(25) & 0.6304(13) & 0.799(11) \\
$\epsilon$ expansion, six loops~\cite{Kompaniets2017}
  & 0.0362(6) & 0.6292(5) & 0.820(7) \\
$\epsilon$ expansion, 8 loops ($\eta$), 7 loops ($\nu,\omega$)~\cite{Shapoval2026}
  & 0.03617(10) & 0.62925(67) & 0.8220(52) \\
Monte Carlo~\cite{Hasenbusch2021} ($\eta,\nu$), \cite{Hasenbusch2010} ($\omega$)
  & 0.036284(40) & 0.62998(5) & 0.832(6) \\
Conformal bootstrap~\cite{Chang2025} ($\eta,\nu$), \cite{Simmons2017} ($\Delta_{\epsilon'}$)
  & 0.036297612(48) & 0.62997097(12) & 0.82968(23) \\
\end{tabular}
\end{ruledtabular}
\end{articlecaption}
\end{minipage}
\articlewideend

\subsection{Strict vs full projections at DE2, DE4 and DE6}

The idea behind the strict implementation is that, in a Taylor expansion of a quantity to a given order in a variable $x$, only terms up to that order should be kept. In the full implementation of the DE, all terms in the vertex products generated by inserting the ansatz into the flow equation are retained before projecting onto the external momentum structures, even if their total degree in the internal and external momenta exceeds the working order of the DE. The strict version takes the logic of the Taylor expansion a step further by discarding such terms from the vertex products before expanding the propagators in the external momenta.

We now analyze these different truncations. We start by comparing in Figure~\ref{fig:endpoints} both prescriptions at all three nontrivial derivative orders and for the three regulators. For each regulator we restrict the displayed interval to the range available at DE6, so the curves can be compared at the same $\alpha$. In particular, the strict--full comparison at fixed $\alpha$ is distinct from comparing separately the optimized truncations: the latter can involve different values of PMS in $\alpha$ for each exponent and prescription.

\articlewidestart
\noindent\begin{minipage}{\linewidth}
\begin{articlecaption}{figure}
\centering
\includegraphics[width=0.94\linewidth]{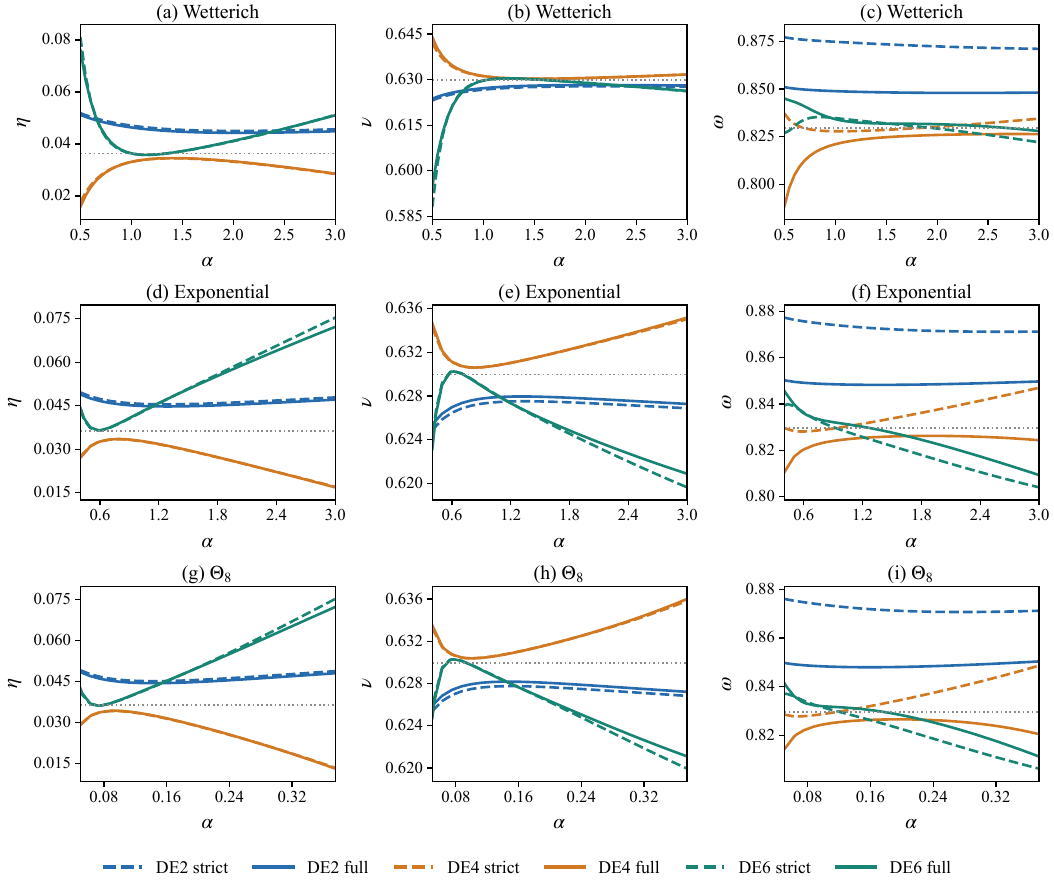}
\caption{Regulator scans for the strict (dashed) and full (solid) projections at DE2, DE4 and DE6. Panels (a), (b) and (c) show ($\eta$), ($\nu$) and ($\omega$), respectively, for the Wetterich regulator; panels (d), (e) and (f) show the same exponents for the exponential regulator; panels (g), (h) and (i) show them for ($\Theta_8$). Blue, orange and green curves correspond to DE2, DE4 and DE6, respectively. The displayed intervals are the ones which are common to the three consecutive orders. Table~\ref{tab:orders} gives the selected values for both prescriptions.}
\label{fig:endpoints}
\end{articlecaption}
\end{minipage}
\articlewideend

It is important to highlight, and evidenced by the data, that the three exponents need not respond in the same way to the additional full terms with respect to the strict version. In particular, close agreement in $\eta$ and $\nu$ at DE6 does not require the same degree of agreement in $\omega$, or the same regulator dependence of the latter. Indeed, observing the curves for $\eta$ and $\nu$ one sees that when going from full to strict, the qualitative behavior of these quantities as a function of the regulator is the same. Moreover, quantitatively the difference of both truncations remain bounded and it becomes negligible at PMS values, which are obtain at almost the same values of $\alpha$.

Critical exponent $\omega$, on the other hand, seems to respond and depend more crucially on the dropped terms if one is to implement the PMS criterion. For any of the three regulator families, already at DE2 there is a marked difference in prediction. As expected, as one goes to DE4 order the difference in prediction diminishes. However, this is only true at optimized PMS values. It can also be seen that since even the concavity of the curve $\omega(\alpha)$ is different at DE4, away from the optima PMS values the predictions for $\omega$ depart rapidly from each other. Interestingly, at order DE6 the predicted values tend to coincide better than previous order predictions although it seems that the full version capture some terms which help stabilize and generate a quasi-plateau close to the reference value.

We now assess how do quantities vary as one interpolates between these two prescriptions. For that, we use $\gamma$ as an interpolating parameter, see Eq.~\eqref{eq:flow-gamma}, and work with Wetterich regulator. The results obtained at DE6 are shown in Table~\ref{tab:interpolation} for the detailed interpolation. We perform a PMS study for each of the considered values of $\gamma$. For reference, we add to this table the variation with $\gamma$ at fixed regulator parameter $\alpha$. 

\articlewidestart
\noindent\begin{minipage}{\linewidth}
\begin{articlecaption}{table}
\caption{Strict-to-full interpolation at order DE6 with Wetterich regulator. The first three exponent columns give the values at fixed $\alpha_{\rm ref}=1.2$. The last three give the selected PMS values, with $\alpha_{\rm ext}$ marking an extended PMS. Their $\gamma=0$ and $\gamma=1$ entries reproduce the DE6 Wetterich values in Table~\ref{tab:orders} before rounding.}
\label{tab:interpolation}
\begin{ruledtabular}
\begin{tabular}{l ccc ccc}
& \multicolumn{3}{c}{At fixed $\alpha_{\rm ref}=1.2$} & \multicolumn{3}{c}{At observable-specific PMS}\\
\cline{2-4}\cline{5-7}
$\gamma$ & $\eta$ & $\nu$ & $\omega$ & $\eta$ & $\nu$ & $\omega$\\ \hline
0 (strict) & 0.035863 & 0.630366 & 0.833661 & \raisebox{-0.5\height}{\shortstack{0.035813\\{\scriptsize$\alpha=1.1448$}}} & \raisebox{-0.5\height}{\shortstack{0.630376\\{\scriptsize$\alpha=1.237$}}} & \raisebox{-0.5\height}{\shortstack{0.835364\\{\scriptsize$\alpha=0.848$}}}\\
0.2 & 0.035856 & 0.630371 & 0.833444 & \raisebox{-0.5\height}{\shortstack{0.035808\\{\scriptsize$\alpha=1.1463$}}} & \raisebox{-0.5\height}{\shortstack{0.630381\\{\scriptsize$\alpha=1.2375$}}} & \raisebox{-0.5\height}{\shortstack{0.835815\\{\scriptsize$\alpha=0.7839$}}}\\
0.4 & 0.035848 & 0.630375 & 0.833226 & \raisebox{-0.5\height}{\shortstack{0.035802\\{\scriptsize$\alpha=1.148$}}} & \raisebox{-0.5\height}{\shortstack{0.630386\\{\scriptsize$\alpha=1.2383$}}} & \raisebox{-0.5\height}{\shortstack{0.836741\\{\scriptsize$\alpha=0.7134$}}}\\
0.6 & 0.035841 & 0.630380 & 0.833005 & \raisebox{-0.5\height}{\shortstack{0.035797\\{\scriptsize$\alpha=1.1492$}}} & \raisebox{-0.5\height}{\shortstack{0.630391\\{\scriptsize$\alpha=1.2391$}}} & \raisebox{-0.5\height}{\shortstack{0.838360\\{\scriptsize$\alpha=0.63987$}}}\\
0.8 & 0.035834 & 0.630384 & 0.832783 & \raisebox{-0.5\height}{\shortstack{0.035792\\{\scriptsize$\alpha=1.1506$}}} & \raisebox{-0.5\height}{\shortstack{0.630396\\{\scriptsize$\alpha=1.2398$}}} & \raisebox{-0.5\height}{\shortstack{0.831783\\{\scriptsize$\alpha_{\rm ext}=1.61996$}}}\\
1 (full) & 0.035827 & 0.630388 & 0.832558 & \raisebox{-0.5\height}{\shortstack{0.035787\\{\scriptsize$\alpha=1.15197$}}} & \raisebox{-0.5\height}{\shortstack{0.630401\\{\scriptsize$\alpha=1.2406$}}} & \raisebox{-0.5\height}{\shortstack{0.831884\\{\scriptsize$\alpha_{\rm ext}=1.62633$}}}\\
\end{tabular}
\end{ruledtabular}
\end{articlecaption}
\end{minipage}
\par\addvspace{12pt}
\noindent\begin{minipage}{\linewidth}
\begin{articlecaption}{figure}
\centering
\includegraphics[width=0.94\linewidth]{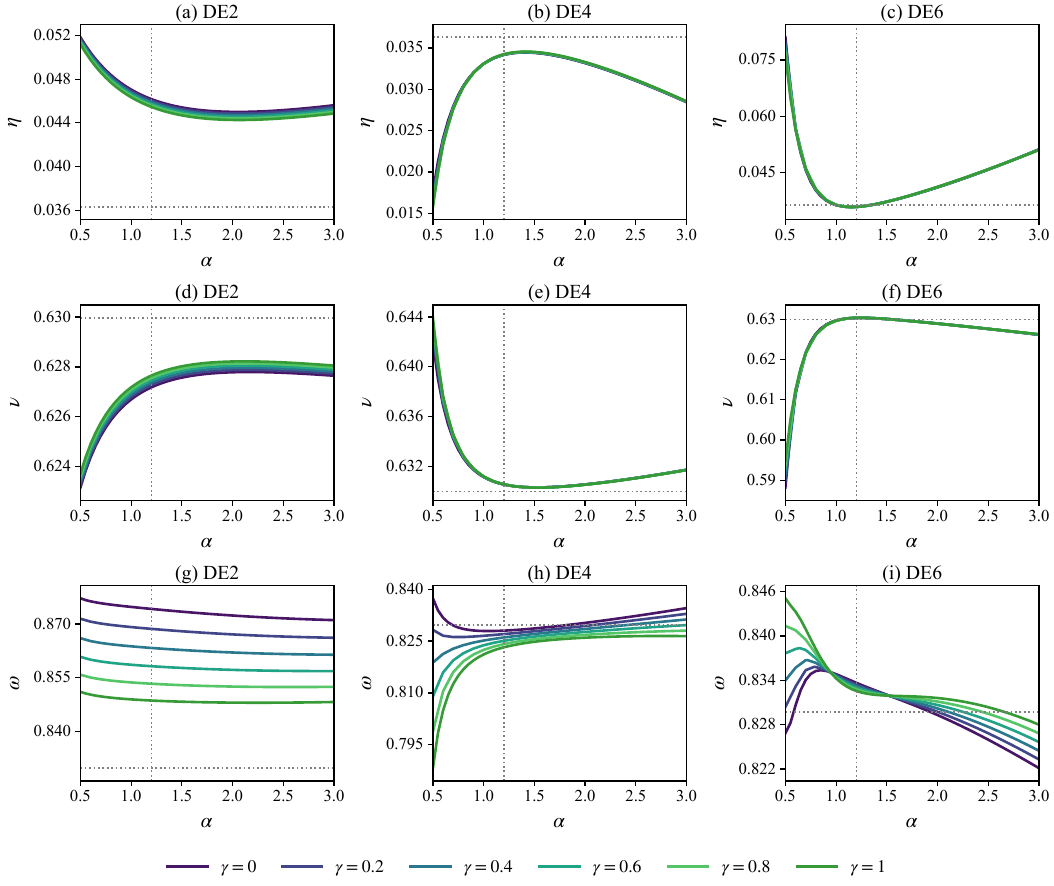}
\caption{Wetterich scans through the strict--full interpolation, with fixed-$\eta$ perturbations. Columns correspond to DE2, DE4 and DE6, and rows to $\eta$, $\nu$ and $\omega$. The six colors identify the calculated $\gamma$ values. The vertical line is the common comparison at $\alpha_{\rm ref}=1.2$, and the horizontal gray line is the bootstrap value. The panels use the common interval $0.5\leq\alpha\leq3$. Table~\ref{tab:interpolation} gives the DE6 values at $\alpha=1.2$ and at the selected PMS values.}
\label{fig:gamma}
\end{articlecaption}
\end{minipage}
\articlewideend

Equation~\eqref{eq:flow-gamma} can be applied at DE2 and DE4 as well as at DE6. We consider $\gamma\in\lbrace0,0.2,0.4,0.6,0.8,1\rbrace$ and solve the fixed-point and spectral problems for the corresponding interpolated flow. These are distinct solutions; the intermediate curves are not interpolations of critical exponents between strict and full values. Since this is to assess the dependence on these terms and not used as a proposed scheme nor anything else, we only implemented the study for the Wetterich regulator, although for the exponential and $\Theta_8$ regulators the fixed $\alpha$ computation for intermediate-$\gamma$ was performed yielding equivalent results. Accompanying Table~\ref{tab:interpolation}, in Fig.~\ref{fig:gamma} we show the actual interpolation as a function of $\alpha$ for Wetterich regulator at the three non-trivial orders. The first thing one notices by observing this figure is that by looking at the curves for $\eta$ and $\nu$ the interpolation is what one could expect from previous results. Additionally, for $\omega$ one can observe the stabilizing role to form the quasi-plateau of the dropped term from the full projection.

Figure~\ref{fig:gamma-fixed} resolves the changes relative to the strict endpoint,
\begin{equation}
 \Delta_\gamma Q=Q(\alpha_{\rm ref},\gamma)-Q(\alpha_{\rm ref},0),
 \label{eq:gamma-shift}
\end{equation}
for all three regulators and derivative orders. At the six sampled $\gamma$ values, each sequence of $\eta$, $\nu$ and $\omega$ is monotonic for each order and regulator: no excursion beyond the endpoint values is resolved by this sampling. This observation does not imply linear dependence on $\gamma$, since both the fixed point and the stability operator change along the interpolation. However, the behavior turn out to be relatively linear

\articlewidestart
\noindent\begin{minipage}{\linewidth}
\begin{articlecaption}{figure}
\centering
\includegraphics[width=0.94\linewidth]{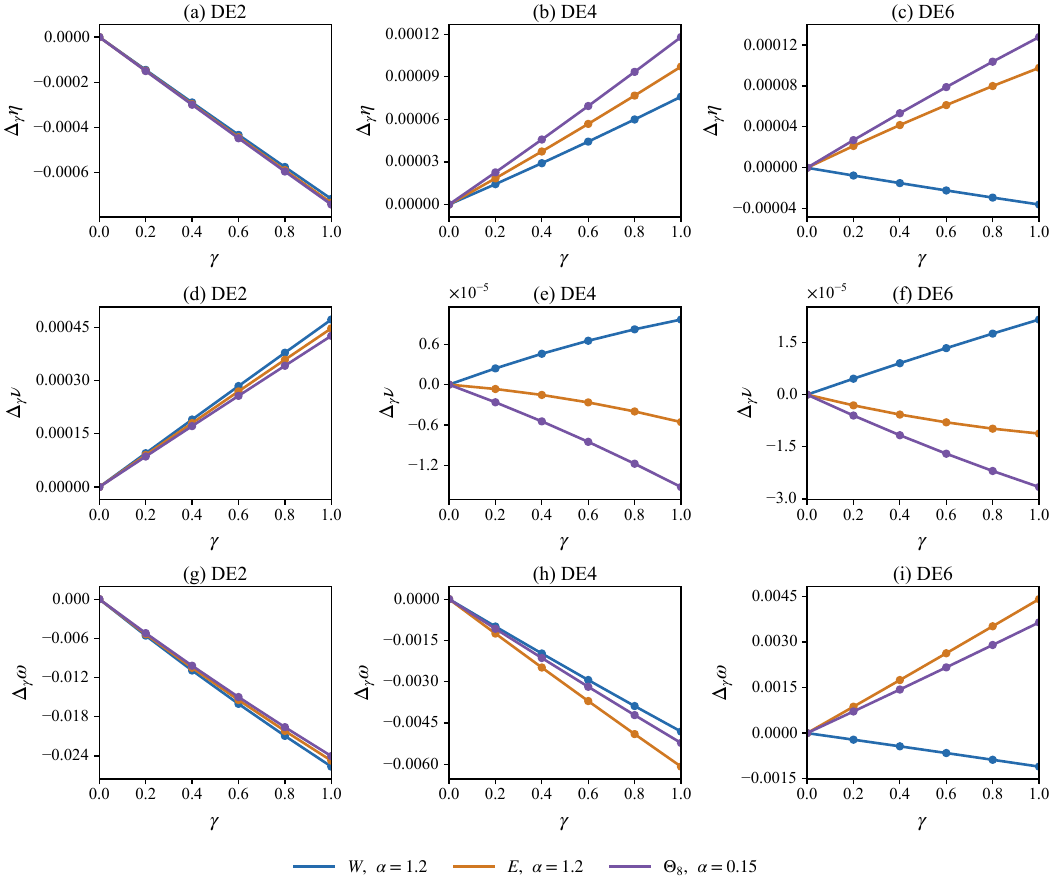}
\caption{Changes from the strict prescription at fixed regulator paramater $\alpha$, Eq.~\eqref{eq:gamma-shift}. Columns show DE2, DE4 and DE6; rows show $\Delta_\gamma\eta$, $\Delta_\gamma\nu$ and $\Delta_\gamma\omega$. Colors distinguish the regulator families, with $\alpha_{\rm ref}=1.2$ for Wetterich and exponential and $0.15$ for $\Theta_8$. Symbols are the six computed $\gamma$ values and connecting lines are guides to the eye. Vertical scales are set separately in each panel. Table~\ref{tab:interpolation} gives the absolute DE6 exponents for Wetterich at $\alpha=1.2$. Perturbations are evaluated at fixed $\eta$.}
\label{fig:gamma-fixed}
\end{articlecaption}
\end{minipage}
\articlewideend

For Wetterich at this common $\alpha$, the magnitude of the strict--full shift in $\omega$ decreases from $0.02563$ at DE2 to $0.004812$ at DE4 and $0.001103$ at DE6. The difference at the full version also decreases with successive orders in the exponential and $\Theta_8$ cuts, but its sign changes: at DE6 the full value is above the strict one for these two regulators, whereas it remains below it for Wetterich. Thus the ordering of the two prescriptions for $\omega$ cannot be inferred from the Wetterich case alone. It is also observed there what was previously mention and that is that the separation for $\eta$ and $\nu$ do not follow the same behavior yielding a saturation or worsening of the yielded prediction: overall, the variation between strict and full is not diminishing from order DE4 to DE6.

Table~\ref{tab:interpolation} retains the detailed DE6 Wetterich comparison between the fixed-$\alpha$ slice and the selected PMS values. The entries at $\gamma=0.8$ and $1$ for optimized $\omega$ use the extended-PMS. Their displacement relative to the ordinary-PMS entries at lower $\gamma$ must be read together with this change of selection criterion, rather than interpreted as a discontinuity of the fixed-$\alpha$ eigenvalue.

\paragraph{Fixed-point profiles.}
Figures~\ref{fig:profiles-low} and \ref{fig:profiles-sixth} show the thirteen DE6 background functions for the Wetterich regulator at $\alpha=1.2$ along the interpolation ${\gamma=0,0.2,0.4,0.6,0.8,1}$. Here $\rho=\tilde\phi^2/2$ is the dimensionless field and $v_*=\partial_\rho u_*$. To quantify the change between the two prescriptions, Table~\ref{tab:shape-background} gives the largest absolute difference on the field grid for each component, divided by the maximum absolute value of that component in the strict solution. At DE6 this difference is below $0.005\%$ for both $v_*$ and $z_*$, but reaches $10.13\%$ for $x_{g*}$. The nearly overlapping curves in the potential sector thus coexist with appreciable differences in individual sixth-order couplings.

\articlewidestart
\noindent\begin{minipage}{\linewidth}
\noindent\begin{minipage}[t]{0.65\linewidth}\vspace{0pt}
\begin{articlecaption}{figure}
\centering
\includegraphics[width=\linewidth]{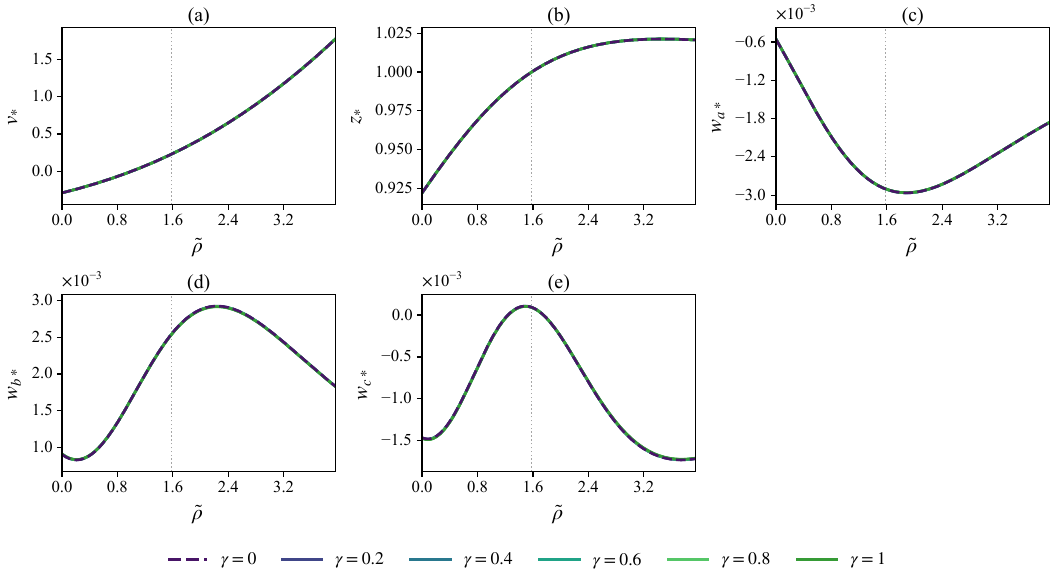}
\caption{DE6 background functions $v_*=\partial_\rho u_*$, $z_*$, $w_{a*}$, $w_{b*}$ and $w_{c*}$ for Wetterich regulator at $\alpha=1.2$. All six calculated $\gamma$ values are shown; $\gamma=0$ is strict and $\gamma=1$ is full. The first component is the derivative of the potential. The eight remaining background functions appear in Fig.~\ref{fig:profiles-sixth}. Table~\ref{tab:shape-background} compares the two prescriptions component by component.}
\label{fig:profiles-low}
\end{articlecaption}
\end{minipage}\hfill
\begin{minipage}[t]{0.32\linewidth}\vspace{0pt}
\begin{articlecaption}{table}
\caption{Strict--full differences between fixed-point profiles for the Wetterich regulator at $\alpha=1.2$. Entries are percentages. Both solutions satisfy $z_*(\rho_{\rm ref})=1$. A dash denotes a component absent at that order.}
\label{tab:shape-background}
\small\setlength{\tabcolsep}{3pt}
\begin{tabular}{@{}lrrr@{}}
\hline
 & DE2 & DE4 & DE6 \\
\hline
$v_{*}$ & 0.7333 & 0.1784 & 0.004413 \\
$z_{*}$ & 0.05357 & 0.03062 & 0.004879 \\
$w_{a*}$ & -- & 0.6346 & 0.1625 \\
$w_{b*}$ & -- & 5.085 & 0.3137 \\
$w_{c*}$ & -- & 6.948 & 0.6841 \\
$x_{a*}$ & -- & -- & 0.7562 \\
$x_{b*}$ & -- & -- & 2.134 \\
$x_{c*}$ & -- & -- & 1.759 \\
$x_{d*}$ & -- & -- & 0.6341 \\
$x_{e*}$ & -- & -- & 2.525 \\
$x_{f*}$ & -- & -- & 2.618 \\
$x_{g*}$ & -- & -- & 10.13 \\
$x_{h*}$ & -- & -- & 5.991 \\
\hline
\end{tabular}
\end{articlecaption}
\end{minipage}
\end{minipage}
\par\addvspace{12pt}
\noindent\begin{minipage}{\linewidth}
\begin{articlecaption}{figure}
\centering
\includegraphics[width=0.97\linewidth]{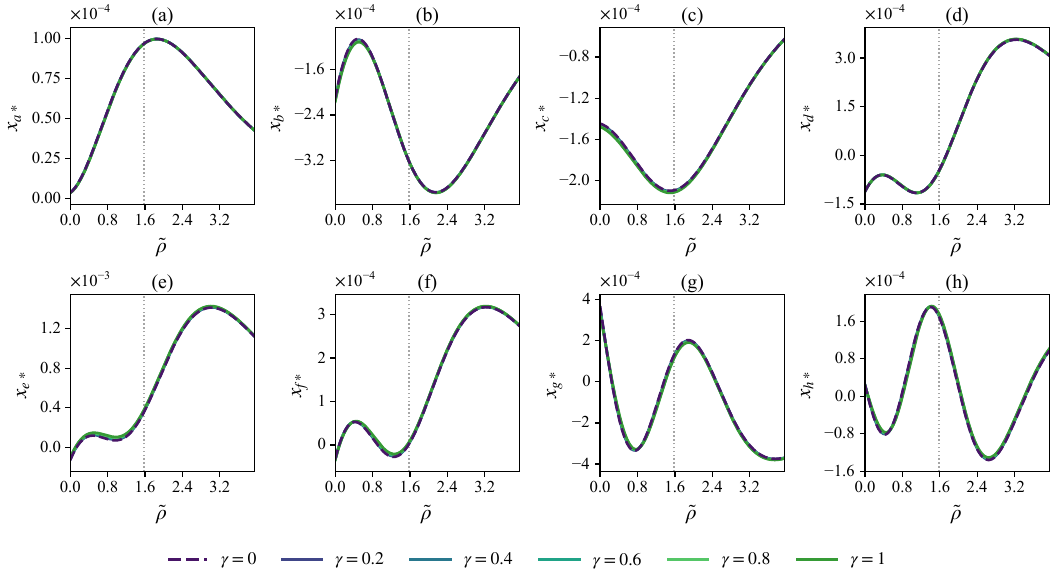}
\caption{All eight sixth-derivative DE6 background functions, $x_{a*},\ldots,x_{h*}$, for Wetterich regulator at $\alpha=1.2$ and the six calculated $\gamma$ values. Colors are the same as in Fig.~\ref{fig:profiles-low}. Together the two figures display the complete DE6 background.}
\label{fig:profiles-sixth}
\end{articlecaption}
\end{minipage}
\articlewideend

\paragraph{Correction to scaling $\omega$.}
To compare the eigenperturbations, let $\mathbf h_s=(\delta v_s,\delta z_s,\ldots)$ denote either the thermal eigenperturbation ($s=\nu$) or the leading irrelevant one ($s=\omega$), with eigenvalues $\lambda_\nu=-1/\nu$ and $\lambda_\omega=\omega$. Each eigenvector has an arbitrary overall amplitude and sign. To compare shapes, we multiply every component of each eigenvector by one common factor, imposing
\begin{equation}
 \delta v_s(\rho_{\rm ref})=1,\qquad s\in\{\nu,\omega\}.
 \label{eq:mode-normalization}
\end{equation}
This fixes one amplitude for each complete vector.

\articlewidestart
\noindent\begin{minipage}{\linewidth}
\begin{articlecaption}{figure}
\centering
\includegraphics[width=0.96\linewidth]{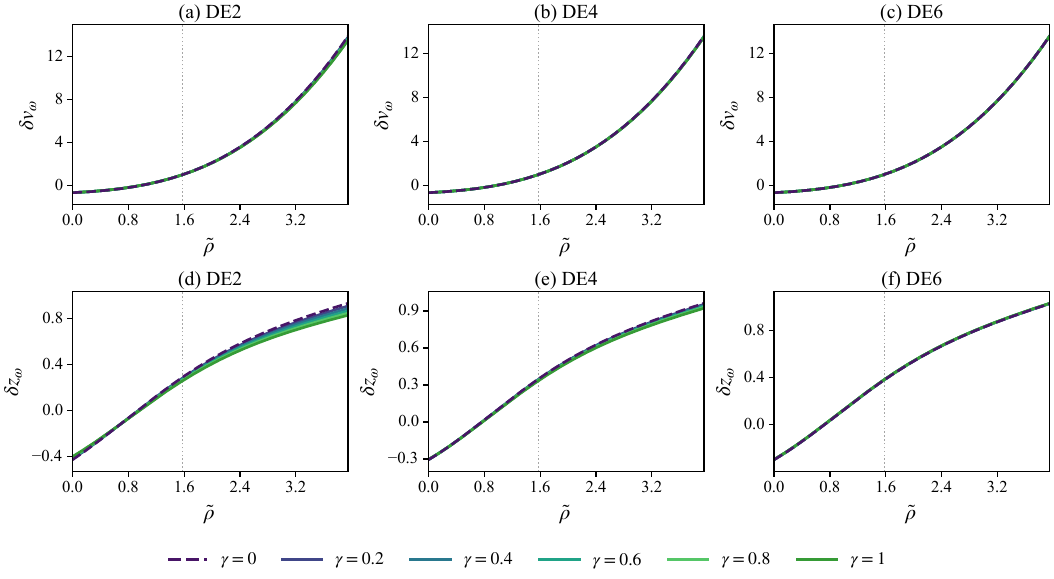}
\caption{The $\delta v_\omega$ and $\delta z_\omega$ components of the leading irrelevant eigenperturbation at DE2, DE4 and DE6 for Wetterich regulator at $\alpha=1.2$. Each panel includes all six $\gamma$ values. One common factor for every component of each eigenvector enforces Eq.~\eqref{eq:mode-normalization}. Agreement at the normalization point in the upper row is imposed; the field dependence away from it is determined by the spectral problem.}
\label{fig:omega-low}
\end{articlecaption}
\end{minipage}
\articlewideend

Figures~\ref{fig:omega-low}--\ref{fig:omega-sixth} display all components present at each order: two at DE2, five at DE4 and thirteen at DE6. Every component is shown at all six $\gamma$ values, using Wetterich regulator with $\alpha=1.2$ and the same field grid. The strict and full eigenvalues are, respectively, $0.874237$ and $0.848604$ at DE2, $0.827999$ and $0.823186$ at DE4, and $0.833661$ and $0.832558$ at DE6. Table~\ref{tab:shape-omega} gives the corresponding differences between eigenvector components.

\articlewidestart
\noindent\begin{minipage}{\linewidth}
\noindent\begin{minipage}[t]{0.65\linewidth}
\vspace{0pt}\begin{articlecaption}{figure}
\centering
\includegraphics[width=\linewidth]{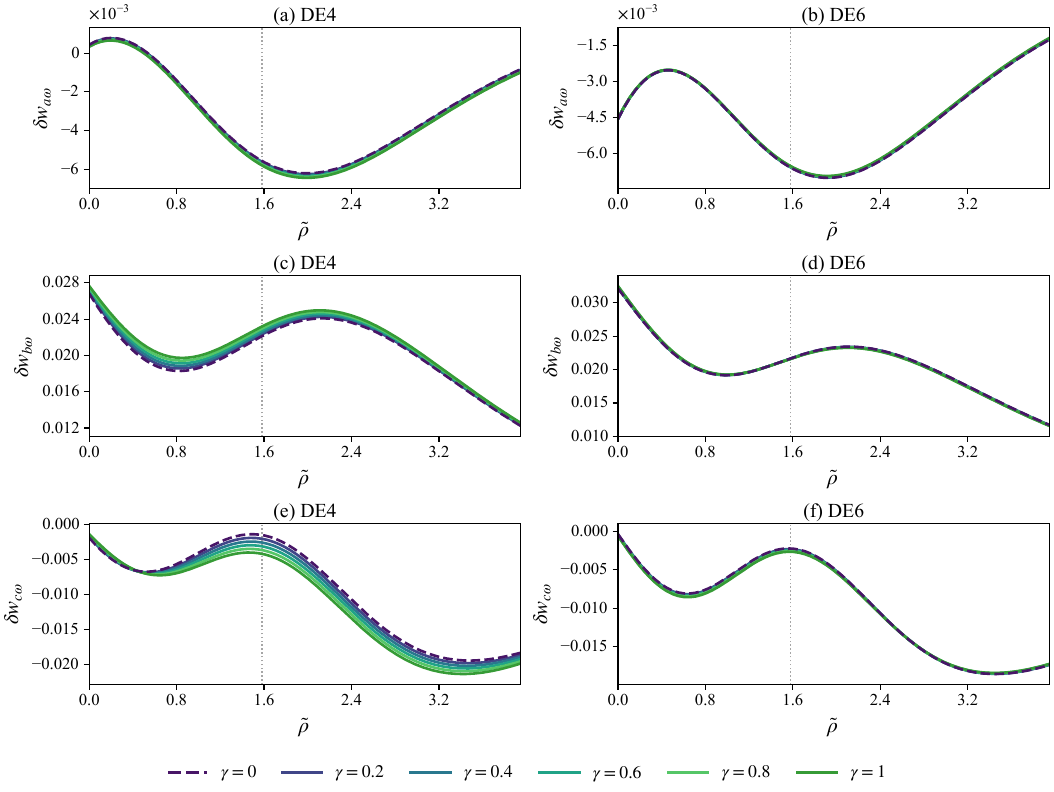}
\caption{The three fourth-derivative components $\delta w_{a\omega}$, $\delta w_{b\omega}$ and $\delta w_{c\omega}$ of the leading irrelevant eigenperturbation at DE4 and DE6. Every panel shows the six calculated $\gamma$ values for Wetterich regulator at $\alpha=1.2$ and the normalization of Fig.~\ref{fig:omega-low}. These components are absent at DE2.}
\label{fig:omega-fourth}
\end{articlecaption}
\end{minipage}\hfill
\begin{minipage}[t]{0.32\linewidth}
\vspace{0pt}\begin{articlecaption}{table}
\centering
\caption{Strict--full shape differences $100d_f^{\omega}$ (\%) for the $\omega$ eigenmode at Wetterich regulator $\alpha=1.2$, with the common normalization $\delta v_{\omega}(\rho_{\rm ref})=1$. A dash denotes a component absent from that derivative order. Tables~\ref{tab:omega-E} and \ref{tab:omega-theta8} give the corresponding exponential and $\Theta_8$ results.}
\label{tab:shape-omega}
\begin{tabular}{lrrr}
\hline
 & DE2 & DE4 & DE6 \\
\hline
$\delta v_{\omega}$ & 2.846 & 0.5974 & 0.1297 \\
$\delta z_{\omega}$ & 11.19 & 4.186 & 0.4288 \\
$\delta w_{a\omega}$ & -- & 3.817 & 1.261 \\
$\delta w_{b\omega}$ & -- & 5.818 & 1.118 \\
$\delta w_{c\omega}$ & -- & 14.34 & 2.689 \\
$\delta x_{a\omega}$ & -- & -- & 1.578 \\
$\delta x_{b\omega}$ & -- & -- & 3.134 \\
$\delta x_{c\omega}$ & -- & -- & 4.729 \\
$\delta x_{d\omega}$ & -- & -- & 2.989 \\
$\delta x_{e\omega}$ & -- & -- & 4.821 \\
$\delta x_{f\omega}$ & -- & -- & 5.926 \\
$\delta x_{g\omega}$ & -- & -- & 18.64 \\
$\delta x_{h\omega}$ & -- & -- & 12.93 \\
\hline
\end{tabular}
\end{articlecaption}
\end{minipage}
\end{minipage}
\par\addvspace{12pt}
\noindent\begin{minipage}{\linewidth}
\begin{articlecaption}{figure}
\centering
\includegraphics[width=0.96\linewidth]{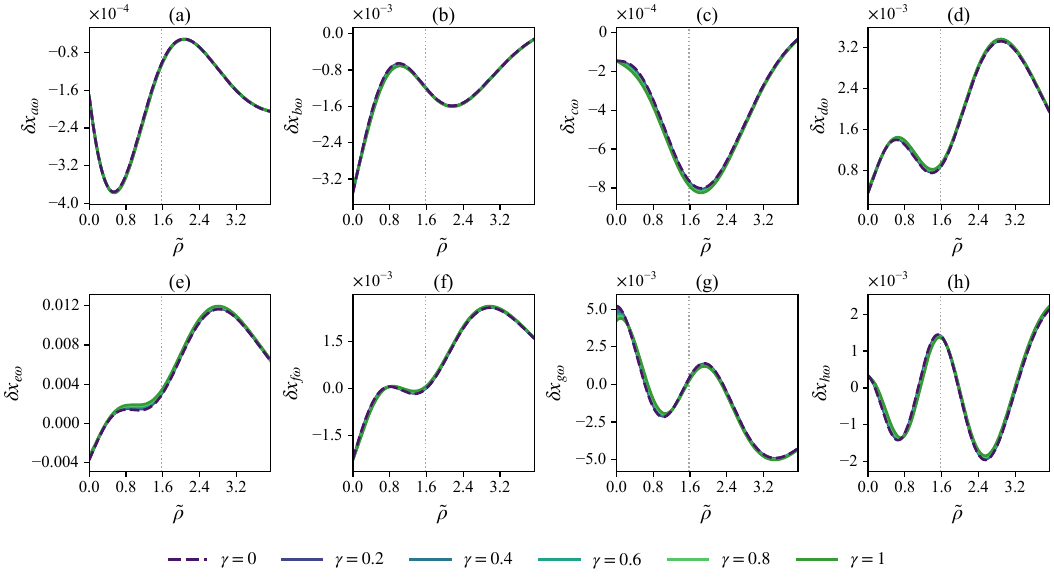}
\caption{All eight sixth-derivative components $\delta x_{a\omega},\ldots,\delta x_{h\omega}$ of the DE6 leading irrelevant eigenperturbation. Each panel includes all six $\gamma$ values for Wetterich regulator at $\alpha=1.2$. The same overall eigenvector normalization is used in Figs.~\ref{fig:omega-low}--\ref{fig:omega-sixth}.}
\label{fig:omega-sixth}
\end{articlecaption}
\end{minipage}
\articlewideend

The closeness of the predicted eigenvalues between the two prescriptions at DE6 do not require every component of the two truncations eigenvectors to coincide. To quantify their shape difference, we define
\begin{equation}
 d_f^{Q}=\frac{\max_i|\delta f_{Q,\rm full}(\rho_i)-\delta f_{Q,\rm strict}(\rho_i)|}
 {\max_i|\delta f_{Q,\rm strict}(\rho_i)|},
 \label{eq:shape-difference}
\end{equation}
after the common normalization above. For $\delta v_\omega$, this difference is approximately $2.85\%$, $0.597\%$ and $0.13\%$ at DE2, DE4 and DE6; for $\delta z_\omega$ it is $11.2\%$, $4.19\%$ and $0.429\%$. The complete set of panels also resolves differences in the higher-derivative sector. The summarizing table for all functions is presented in percentage in Table~\ref{tab:shape-omega} with $100\,d_f^\omega$. From it, we can see that the typical behavior as one increases order is consistent with an improvement on the computation and this is also de case for $\omega$. 

\articlewidestart
\noindent\begin{minipage}{\linewidth}
\begin{articlecaption}{figure}
\centering
\includegraphics[width=0.96\linewidth]{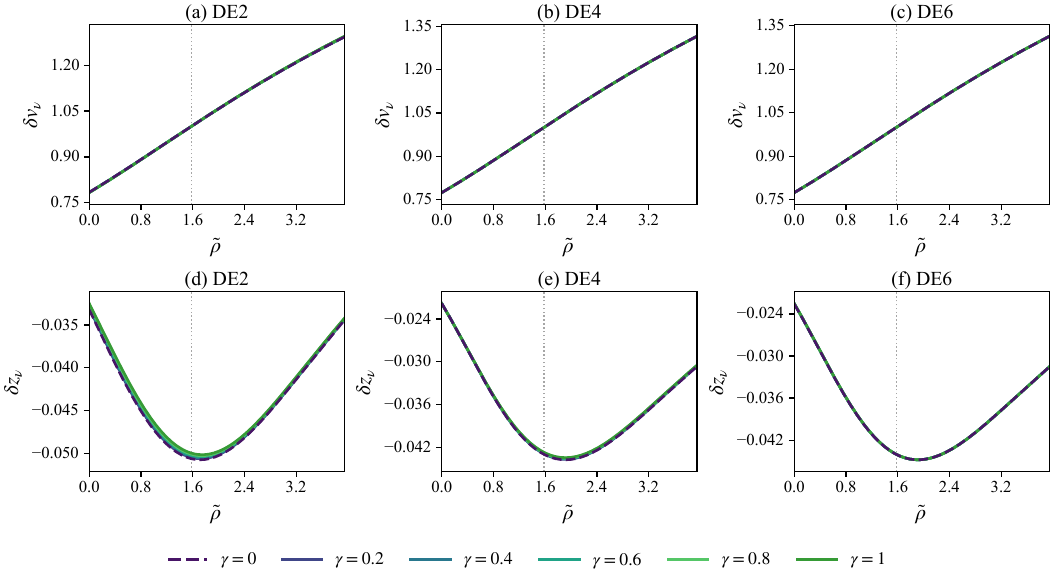}
\caption{Thermal eigenperturbation components $\delta v_\nu$ and $\delta z_\nu$ at DE2, DE4 and DE6, associated with $\lambda_\nu=-1/\nu$. Every panel includes the six calculated $\gamma$ values for Wetterich at $\alpha=1.2$. The common normalization is $\delta v_\nu(\rho_{\rm ref})=1$, applied to every component of each eigenvector through one overall factor.}
\label{fig:nu-low}
\end{articlecaption}
\end{minipage}
\articlewideend

\paragraph{Thermal eigenperturbation $\nu$.} The same analysis performed for $\omega$ is now presented for $\nu$. Figures~\ref{fig:nu-low}--\ref{fig:nu-sixth} complete the profile comparison with the relevant eigenperturbation that determines $\nu$. Its components are denoted by $\delta f_\nu$, and the associated eigenvalue is $\lambda_\nu=-1/\nu$. The panels show all two, five and thirteen components at DE2, DE4 and DE6, respectively, for every calculated $\gamma$ with Wetterich regulator using $\alpha=1.2$. These modes use the single-factor normalization in Eq.~\eqref{eq:mode-normalization}.

\articlewidestart
\noindent\begin{minipage}{\linewidth}
\noindent\begin{minipage}[t]{0.65\linewidth}
\vspace{0pt}\begin{articlecaption}{figure}
\centering
\includegraphics[width=\linewidth]{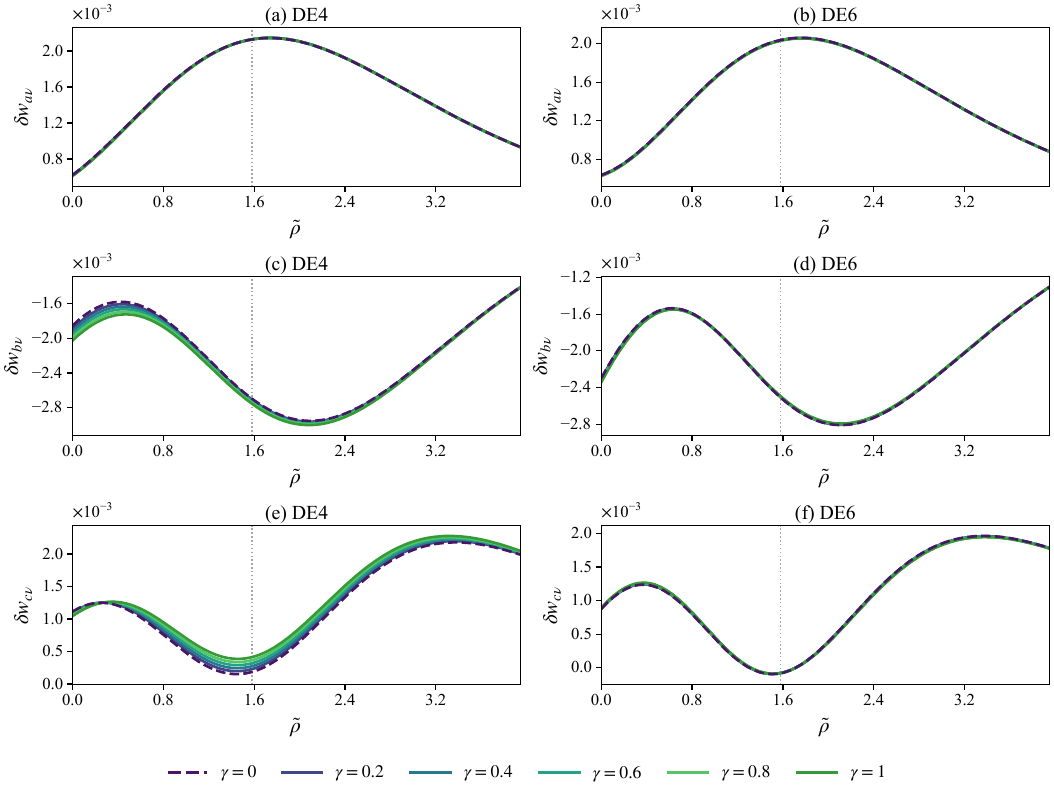}
\caption{All three fourth-derivative components of the thermal eigenperturbation, $\delta w_{a\nu}$, $\delta w_{b\nu}$ and $\delta w_{c\nu}$, at DE4 and DE6. Each panel shows all six $\gamma$ values for Wetterich regulator at $\alpha=1.2$ with the normalization of Fig.~\ref{fig:nu-low}.}
\label{fig:nu-fourth}
\end{articlecaption}
\end{minipage}\hfill
\begin{minipage}[t]{0.32\linewidth}
\vspace{0pt}\begin{articlecaption}{table}
\centering
\caption{Strict--full shape differences $100d_f^\nu$ (\%) for the $\nu$ eigenmode with Wetterich regulator at $\alpha=1.2$, with the common normalization $\delta v_{\nu}(\rho_{\rm ref})=1$. A dash denotes a component absent from that derivative order. Tables~\ref{tab:nu-E} and \ref{tab:nu-theta8} give the corresponding exponential and $\Theta_8$ results.}
\label{tab:shape-nu}
\begin{tabular}{lrrr}
\hline
 & DE2 & DE4 & DE6 \\
\hline
$\delta v_{\nu}$ & 0.1866 & 0.002182 & 0.008385 \\
$\delta z_{\nu}$ & 1.930 & 0.6887 & 0.1702 \\
$\delta w_{a\nu}$ & -- & 0.7389 & 0.4953 \\
$\delta w_{b\nu}$ & -- & 5.908 & 1.634 \\
$\delta w_{c\nu}$ & -- & 10.95 & 1.611 \\
$\delta x_{a\nu}$ & -- & -- & 1.250 \\
$\delta x_{b\nu}$ & -- & -- & 2.351 \\
$\delta x_{c\nu}$ & -- & -- & 2.791 \\
$\delta x_{d\nu}$ & -- & -- & 1.310 \\
$\delta x_{e\nu}$ & -- & -- & 3.819 \\
$\delta x_{f\nu}$ & -- & -- & 3.425 \\
$\delta x_{g\nu}$ & -- & -- & 12.16 \\
$\delta x_{h\nu}$ & -- & -- & 11.52 \\
\hline
\end{tabular}
\end{articlecaption}
\end{minipage}
\end{minipage}
\par\addvspace{12pt}
\noindent\begin{minipage}{\linewidth}
\begin{articlecaption}{figure}
\centering
\includegraphics[width=0.96\linewidth]{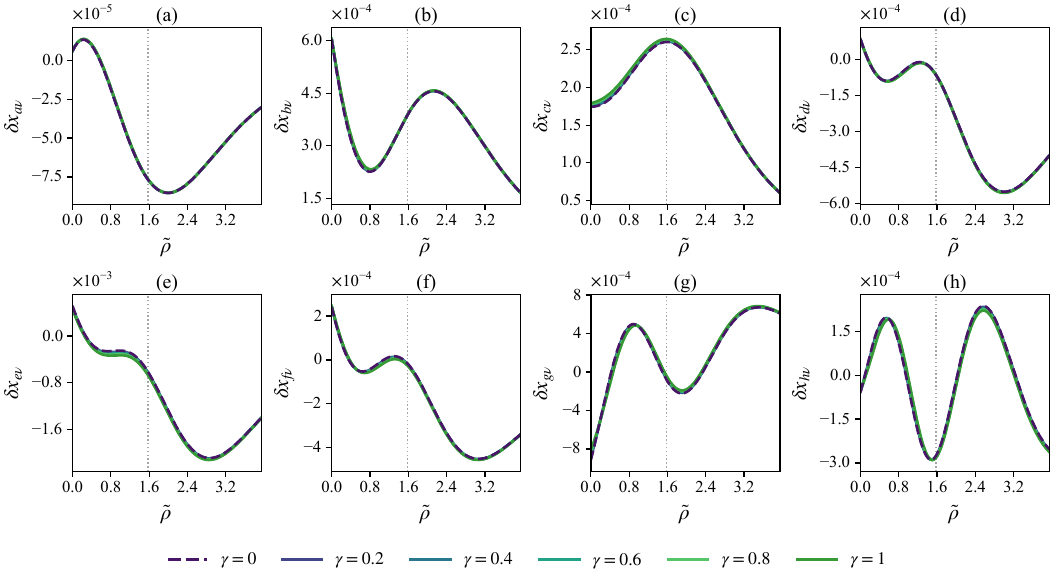}
\caption{All eight sixth-derivative components $\delta x_{a\nu},\ldots,\delta x_{h\nu}$ of the DE6 thermal eigenperturbation. We use the same six values of $\gamma$, the Wetterich regulator at $\alpha=1.2$, and the same eigenvector normalization as in Figs.~\ref{fig:nu-low} and \ref{fig:nu-fourth}.}
\label{fig:nu-sixth}
\end{articlecaption}
\end{minipage}
\articlewideend

The small strict--full shift in $\nu$ coexists with larger differences in individual eigenvector components. For Wetterich regulator, $100d_v^\nu$ is $0.187\%$, $0.00218\%$ and $0.00839\%$ at DE2, DE4 and DE6, respectively (Table~\ref{tab:shape-nu}). The two prescriptions agree particularly closely on the thermal potential component at DE4, which may help explain the modest change in $\nu$ at DE6. Moreover, for the sake of the argument, if one is to ignore fourth order, the observed improvement from LPA$\to$DE2 and DE2$\to$DE6 is on the expected range. In contrast, the behavior for $\omega$ is that $\delta v_\omega$ decreases at each order (Table~\ref{tab:shape-omega}), and many of the other components show reductions of order four to nine~\cite{Balog2019}. 

Overall, at DE6 the largest difference in both perturbations occurs in $\delta x_g$ for all three regulators. For the exponential and $\Theta_8$ regulators it reaches $17.67\%$ and $21.38\%$, respectively, in the thermal mode associated with $\nu$, and $28.46\%$ and $25.97\%$ in the leading irrelevant mode associated with $\omega$. Appendix~\ref{app:profile-regulators} gives the corresponding comparisons for the fixed point and both eigenperturbations with the exponential and $\Theta_8$ regulators.

\subsection{Computational cost}

The strict version of the DE expansion was put forward in \cite{Balog2019} as a way of reducing the high numerical cost that a full calculation would imply.

The $\gamma$-endpoint prescriptions, strict and full, evolve the same number of functions at a given order: two at DE2, five at DE4 and thirteen at DE6. Strict truncation reduces the algebra and the required integral catalog without reducing that field content. For the timing comparison, the strict prescriptions evaluate only integrals required by the strict background equations and their complete linearization, including the propagator variations.

Table~\ref{tab:cost} reports equation sizes and solver CPU times for Wetterich at $\alpha=2$, using $N=151$, one logical CPU and the same numerical tolerances within each comparison. The fixed-point seed is reset before every repetition and is identical for the two prescriptions at each order. At each order, we report the mean CPU time and sample standard deviation for each prescription over five paired runs. Perturbation times include construction of the fixed-$\eta$ operator and the spectral solution for $\nu$ and $\omega$.

\par\addvspace{7pt}
\noindent\begin{minipage}{\columnwidth}
\begin{articlecaption}{table}
\centering
\caption{Computational cost for Wetterich at $\alpha=2$, $N=151$, and fixed-$\eta$ perturbations, on one logical CPU. Times are means over five runs; parentheses give the sample standard deviation in the final digits.}
\label{tab:cost}
\begin{ruledtabular}
\begin{tabular}{lrrr}
Version & Eqs. size (KB) & F.P. time (s) & Pert. time (s) \\
\hline
$\partial^2$ strict & 1 & $31.5(30)$ & $5.11(52)$ \\
$\partial^2$ full & 1 & $48.4(33)$ & $5.70(42)$ \\
$\partial^4$ strict & 16 & $189.0(17)$ & $29.15(60)$ \\
$\partial^4$ full & 43 & $426.2(33)$ & $56.34(74)$ \\
$\partial^6$ strict & 336 & $1450(310)$ & $145(31)$ \\
$\partial^6$ full & 3543 & $4090(700)$ & $293(61)$ \\
\end{tabular}
\end{ruledtabular}
\end{articlecaption}
\end{minipage}
\par\addvspace{7pt}

At DE2 the strict background/fixed-point took three Newton iterations and the full background/fixed-point took four. Both prescriptions took three updates at DE4 and four at DE6. After the initial diagonalization, each eigenvector required two Newton iterations, except for the thermal perturbation in the full DE2 calculation, which required one. The strict implementation reduces the DE6 background/fixed-point time by a factor of about 2.82 and the perturbation time by about $2.02$. These measurements characterize the stated implementation and numerical conditions (see Appendix~\ref{app:numerical-details}); equation size and time need not decrease by the same factor.

As a final remark it is worth mentioning that the implementations of any of the DE prescriptions is computationally markedly cheaper than Monte-Carlo simulations or Conformal Bootstrap calculations that surpass the DE6 precision.

\section{Conclusions}\label{sec:conclusions}

We implemented for the first time the full DE sixth order calculation of the three-dimensional Ising model and computed $\eta$, $\nu$ and $\omega$ predictions, the latter being previously unavailable, with associated error bars. At sixth order in the derivative expansion, the strict and full flows of the three-dimensional Ising model give compatible values of $\eta$ and $\nu$ using PMS criterion. However, for $\omega$ the strict equations appear to suppress stabilizing terms which seem to play an important role in the accurate determination of the exponent. In the full implementation this leads to the absence of an absolute extreme value for $\omega$ and requires the implementation of the extended-PMS. In contrast, in the strict DE6 implementation an extremum for $\omega$ is present but the quasi-plateau giving rise to the extended PMS is absent leading to a worse prediction when compared to reference values. This, nevertheless, may be overcome by computing the critical exponent using the value of $\alpha$ from the PMS of $\eta$ or $\nu$ as it yields similar estimates for $\omega$ to those of the full prescription at with the extended-PMS criterion. 

The full calculation retains all products generated by the sixth-order ansatz in contrast with the strict implementation which discards them. We provide empirical evidence that retaining the extra terms present in the full prescription and absent in the strict prescription has little effect on the predictions and entails a substantially greater computational cost. This is a practical reason to use the strict prescription in further calculations of the same spectrum. 

The comparison between orders leads to a different conclusion from the comparison between prescriptions. For $\eta$ and $\omega$ it is clear that the sixth-order computation improves with respect to that of the fourth-order and with the expected quantitative behavior of reducing the error in a factor of around $\tiny 1/4$. For $\nu$, the proximity of the crossing in spatial dimension makes the DE4--DE6 shift at $d=3$ a poor measure of the truncation error. Because of this, we apply the DE4 uncertainty also to the DE6 predictions. Nevertheless, the two DE6 estimates in Table~\ref{tab:benchmark} move closer to the reference conformal bootstrap values, although this is a minor improvement. Close agreement between two projections of the same ansatz is therefore insufficient, on its own, to establish that adding two derivatives has increased accuracy. Apart from the unusually close DE4 and DE6 estimates of $\nu$, the changes across successive orders are broadly consistent with the expected reduction by a factor of four to nine.

Evidence was presented that this close agreement between DE4 and DE6 is related to a unexpectedly well behaved DE4 prediction. The reported results also put forward a plausible explanation for the DE4 behavior and its ``particularly good'' behavior of $\nu$: the potential sector of the associated perturbation appears to be substantially well resolved at this order, as discussed in the text. It is then natural to explore the possibility that a better determination of this sector by some other strategy could lead to an improvement. In this regard, two calculations could further test the accuracy of the expansion. First, incorporating information from conformal symmetry may be of help for determining more accurately fixed-point solutions and its perturbation or be used as an independent criterion for the fixing of critical exponent used for PMS~\cite{Composite2024,Conformal2026}. Second and complementary, going to higher orders in the DE and computing $\eta$ and $\nu$ at DE8 with the same normalization and regulator families would supply the next order needed to decide whether the improvement in the accuracy of critical exponents continues. 

This work lays the groundwork for a strict DE8 calculation. An extension of the DE6 implementation to $O(N>1)$ would establish whether the cost advantage and agreement between prescriptions survive the additional longitudinal and transverse structures.

\begin{acknowledgments}
The author is grateful to Nicol\'as Wschebor, Bertrand Delamotte, Ivan Balog and Alessandro Codello for helpful discussions. The author is also very grateful to Bertrand Delamotte and Nicol\'as Wschebor for valuable comments on a previous version of this manuscript. G. De Polsi acknowledges support from the Programa de Desarrollo de las Ciencias Básicas (PEDECIBA) and from the grant of number FCE-3-2024-1-180709 of the Agencia Nacional de Investigación e Innovación (Uruguay).
\end{acknowledgments}

\appendix
\section{Numerical implementation}\label{app:numerical-details}

We describe the implementation on which the numerical procedure is based. The field variable in this appendix is the dimensionless invariant $\rho=\tilde\phi^2/2$. The code represents each running function by its values at equally spaced points $\rho_i=i\,\Delta\rho$ on a finite interval. It evolves $v(\rho)=\partial_\rho u(\rho)$, which removes the arbitrary additive constant in the potential. In particular, the potential contribution to the inverse propagator on a constant background is $v+2\rho v'$. At sixth order there are thirteen profiles, namely $v$, $z$, three four-derivative functions and eight six-derivative functions. The condition $z(\rho_{\rm ref})=1$ fixes one grid value, leaving $13N_\rho-1$ unknowns. A 11-point finite-difference stencil gives field derivatives through sixth order. It is centered in the interior and shifts towards the interior at the first and last five nodes.

The radial momentum integrals contain products of propagators, derivative of propagators times some power of the internal momentum times the cutoff insertion. A vector-valued adaptation of the QUADPACK quadrature integrates the corresponding kernels together with a Gauss--Kronrod rule.
Critical exponent $\eta$ is computed at the normalization point by requiring the vanishing of the flow of $z$. This is, by solving $\beta_z(\rho_{\rm ref})=0$. For an interpolated flow this condition applies to the combined right-hand side at the chosen $\gamma$. At the fixed point it determines the background value $\eta_*$.

We solve the discretized fixed-point equations by Newton iteration~\cite{DePolsi2020}. For the three-dimensional DE2--DE6 calculations in Table~\ref{tab:orders}, let $F$ collect all grid values and let $a$ label the component $F_a=z(\rho_{\rm ref})=1$. At each iteration, $\beta_a(F;\eta(F))=0$ determines $\eta(F)$. Differentiating this condition gives the Jacobian of the remaining equations for $i,j\ne a$,
\begin{equation}\label{eq:stabmat}
 M_{ij}=\frac{d\beta_i}{dF_j}
 =\frac{\partial\beta_i}{\partial F_j}
 -\frac{\partial\beta_i}{\partial\eta}
  \frac{\partial\beta_a/\partial F_j}{\partial\beta_a/\partial\eta}.
\end{equation}
We evaluate the partial derivatives analytically, using the finite-difference weights for derivatives with respect to the field. We solve $M\,\delta F=-\beta$ on the independent components by LU factorization and monitor the maximum absolute residual, defined as
\begin{equation}\label{eq:resid}
 {\cal R}={\rm max}_{i,f}|\beta_f(\rho_i)|.
\end{equation}

To compute the spectrum, we linearize the flow at $F_*$ with $\eta$ held fixed at $\eta_*$. The second term in Eq.~\eqref{eq:stabmat} is therefore absent, and the perturbation $\delta z(\rho_{\rm ref})$ is free to vary. At DE6 the spectral operator $L_*$ acts on $13N_\rho$ components, while the Newton system has $13N_\rho-1$ unknowns. The eigenvalue problem is
\begin{equation}
    L_* h=\lambda h,\qquad L_*h=\left.\frac{d}{d\epsilon} \beta(F_*+\epsilon h;\eta_*)\right|_{\epsilon=0}.
\end{equation}
With the convention $t=\ln(k/\Lambda)$ the eigenvalue signs are $\lambda_\nu<0$ and $\lambda_{\rm irr}>0$, giving $\nu=-1/\lambda_\nu$ and $\omega=\lambda_{\rm irr}$. For the strict prescription the linearization acts on the strict background equations, including their propagator variations. The same construction applies at each intermediate $\gamma$.

The comparison calls for following one Wilson--Fisher solution from the strict prescription with $\gamma=0$ to the full one with $\gamma=1$. At fixed $\alpha$, the natural seed for a new $\gamma$ is the converged profile at the preceding $\gamma$. Continuation at fixed $\gamma$ then supplies the scan in $\alpha$. We check the identification of the branch by comparing normalized eigenvectors at neighboring points.

For the observable PMS estimates, the stationary condition is applied to each exponent separately. An interior extremum can be bracketed and refined with additional points on both sides if needed but since the variation around the extrema is small within the $\alpha$-discretization, we use the value of $\alpha$ that is maximum or minimum. When extended-PMS is to be applied, the procedure is to look for the inflection point corresponding to a local minimum of the discretized $\alpha$-derivative.

For this work we have absorbed the angular integration into a redefinition of the field coordinate and functions, this is equivalent to set $v_d=1$ in expressions. We set the parameters as $N_\rho=151$, $\Delta\rho=1/750$ and
$\rho_{\rm ref}=60\Delta\rho$. The momentum integrals are integrated between $0\le q/k\le10$ for the exponential and Wetterich regulator and between $0\le q/k\le1$ for $\Theta_8$ with requested absolute and relative tolerances of $3\times10^{-15}$. The residual target given in Eq.~\eqref{eq:resid} was set to $2\times10^{-11}$ for the convergence of the fixed point.

\articlewidestart
\section{Profiles for the exponential and \texorpdfstring{$\Theta_8$}{Theta-8} regulators}
\label{app:profile-regulators}
In this Appendix we present Tables~\ref{tab:background-E}--\ref{tab:nu-theta8} that give the strict--full differences for each fixed-point and eigenvector component at $\alpha=1.2$ (exponential) and $\alpha=0.15$ ($\Theta_8$). As in Eq.~\eqref{eq:shape-difference}, each entry is the maximum absolute difference on the 151-point grid, in percent of the maximum absolute strict component. At $\rho_{\rm ref}=0.08$ we set $z_*=1$ for each background and $\delta v_s=1$ for each eigenvector ($s=\omega,\nu$). Dashes denote absent components. At DE6 the two $z_*$ profiles differ by less than $0.01\%$ for either regulator. The largest fixed-point difference occurs in $x_{h*}$ and reaches $10.74\%$ (exponential) and $11.09\%$ ($\Theta_8$).

\noindent\begin{minipage}[t]{0.32\linewidth}\vspace{0pt}
\begin{articlecaption}{table}
\caption{Fixed-point profiles for the exponential regulator at $\alpha=1.2$. Strict--full differences in percent.}
\label{tab:background-E}
\small\renewcommand{\arraystretch}{0.95}\setlength{\tabcolsep}{3pt}
\begin{tabular}{@{}lrrr@{}}
\hline
 & DE2 & DE4 & DE6 \\
\hline
$v_{*}$ & 0.7282 & 0.1981 & 0.1523 \\
$z_{*}$ & 0.05350 & 0.03743 & 0.007292 \\
$w_{a*}$ & -- & 0.8837 & 0.2908 \\
$w_{b*}$ & -- & 7.294 & 4.675 \\
$w_{c*}$ & -- & 6.910 & 4.140 \\
$x_{a*}$ & -- & -- & 0.8269 \\
$x_{b*}$ & -- & -- & 4.014 \\
$x_{c*}$ & -- & -- & 5.149 \\
$x_{d*}$ & -- & -- & 3.514 \\
$x_{e*}$ & -- & -- & 4.387 \\
$x_{f*}$ & -- & -- & 3.384 \\
$x_{g*}$ & -- & -- & 7.019 \\
$x_{h*}$ & -- & -- & 10.74 \\
\hline
\end{tabular}
\end{articlecaption}
\end{minipage}\hfill%
\begin{minipage}[t]{0.32\linewidth}\vspace{0pt}
\begin{articlecaption}{table}
\caption{Leading irrelevant mode ($\omega$) for the exponential regulator at $\alpha=1.2$. Strict--full differences in percent.}
\label{tab:omega-E}
\small\renewcommand{\arraystretch}{0.95}\setlength{\tabcolsep}{3pt}
\begin{tabular}{@{}lrrr@{}}
\hline
 & DE2 & DE4 & DE6 \\
\hline
$\delta v_{\omega}$ & 2.389 & 0.6748 & 0.4347 \\
$\delta z_{\omega}$ & 10.36 & 4.537 & 3.285 \\
$\delta w_{a\omega}$ & -- & 1.887 & 3.364 \\
$\delta w_{b\omega}$ & -- & 8.264 & 5.721 \\
$\delta w_{c\omega}$ & -- & 15.83 & 11.99 \\
$\delta x_{a\omega}$ & -- & -- & 2.207 \\
$\delta x_{b\omega}$ & -- & -- & 9.857 \\
$\delta x_{c\omega}$ & -- & -- & 14.69 \\
$\delta x_{d\omega}$ & -- & -- & 12.28 \\
$\delta x_{e\omega}$ & -- & -- & 6.965 \\
$\delta x_{f\omega}$ & -- & -- & 10.86 \\
$\delta x_{g\omega}$ & -- & -- & 28.46 \\
$\delta x_{h\omega}$ & -- & -- & 23.79 \\
\hline
\end{tabular}
\end{articlecaption}
\end{minipage}\hfill%
\begin{minipage}[t]{0.32\linewidth}\vspace{0pt}
\begin{articlecaption}{table}
\caption{Thermal mode ($\nu$) for the exponential regulator at $\alpha=1.2$. Strict--full differences in percent.}
\label{tab:nu-E}
\small\renewcommand{\arraystretch}{0.95}\setlength{\tabcolsep}{3pt}
\begin{tabular}{@{}lrrr@{}}
\hline
 & DE2 & DE4 & DE6 \\
\hline
$\delta v_{\nu}$ & 0.1880 & 0.006440 & 0.01525 \\
$\delta z_{\nu}$ & 2.069 & 0.6782 & 0.4191 \\
$\delta w_{a\nu}$ & -- & 1.310 & 0.5670 \\
$\delta w_{b\nu}$ & -- & 9.533 & 6.824 \\
$\delta w_{c\nu}$ & -- & 12.33 & 6.400 \\
$\delta x_{a\nu}$ & -- & -- & 0.9894 \\
$\delta x_{b\nu}$ & -- & -- & 5.594 \\
$\delta x_{c\nu}$ & -- & -- & 6.377 \\
$\delta x_{d\nu}$ & -- & -- & 5.946 \\
$\delta x_{e\nu}$ & -- & -- & 5.006 \\
$\delta x_{f\nu}$ & -- & -- & 5.088 \\
$\delta x_{g\nu}$ & -- & -- & 17.67 \\
$\delta x_{h\nu}$ & -- & -- & 15.87 \\
\hline
\end{tabular}
\end{articlecaption}
\end{minipage}\par
\addvspace{8pt}
\noindent\begin{minipage}[t]{0.32\linewidth}\vspace{0pt}
\begin{articlecaption}{table}
\caption{Fixed-point profiles for the $\Theta_8$ regulator at $\alpha=0.15$. Strict--full differences in percent.}
\label{tab:background-theta8}
\small\renewcommand{\arraystretch}{0.95}\setlength{\tabcolsep}{3pt}
\begin{tabular}{@{}lrrr@{}}
\hline
 & DE2 & DE4 & DE6 \\
\hline
$v_{*}$ & 0.7432 & 0.1880 & 0.1383 \\
$z_{*}$ & 0.09621 & 0.05469 & 0.009805 \\
$w_{a*}$ & -- & 0.9444 & 0.2346 \\
$w_{b*}$ & -- & 7.548 & 4.321 \\
$w_{c*}$ & -- & 6.719 & 3.919 \\
$x_{a*}$ & -- & -- & 0.8513 \\
$x_{b*}$ & -- & -- & 4.075 \\
$x_{c*}$ & -- & -- & 5.601 \\
$x_{d*}$ & -- & -- & 3.650 \\
$x_{e*}$ & -- & -- & 4.401 \\
$x_{f*}$ & -- & -- & 3.575 \\
$x_{g*}$ & -- & -- & 7.185 \\
$x_{h*}$ & -- & -- & 11.09 \\
\hline
\end{tabular}
\end{articlecaption}
\end{minipage}\hfill%
\begin{minipage}[t]{0.32\linewidth}\vspace{0pt}
\begin{articlecaption}{table}
\caption{Leading irrelevant mode ($\omega$) for the $\Theta_8$ regulator at $\alpha=0.15$. Strict--full differences in percent.}
\label{tab:omega-theta8}
\small\renewcommand{\arraystretch}{0.95}\setlength{\tabcolsep}{3pt}
\begin{tabular}{@{}lrrr@{}}
\hline
 & DE2 & DE4 & DE6 \\
\hline
$\delta v_{\omega}$ & 1.853 & 0.5019 & 0.2795 \\
$\delta z_{\omega}$ & 9.853 & 4.145 & 1.748 \\
$\delta w_{a\omega}$ & -- & 1.976 & 3.302 \\
$\delta w_{b\omega}$ & -- & 9.510 & 5.463 \\
$\delta w_{c\omega}$ & -- & 15.13 & 10.54 \\
$\delta x_{a\omega}$ & -- & -- & 2.652 \\
$\delta x_{b\omega}$ & -- & -- & 10.23 \\
$\delta x_{c\omega}$ & -- & -- & 15.50 \\
$\delta x_{d\omega}$ & -- & -- & 12.50 \\
$\delta x_{e\omega}$ & -- & -- & 6.735 \\
$\delta x_{f\omega}$ & -- & -- & 10.84 \\
$\delta x_{g\omega}$ & -- & -- & 25.97 \\
$\delta x_{h\omega}$ & -- & -- & 23.77 \\
\hline
\end{tabular}
\end{articlecaption}
\end{minipage}\hfill%
\begin{minipage}[t]{0.32\linewidth}\vspace{0pt}
\begin{articlecaption}{table}
\caption{Thermal mode ($\nu$) for the $\Theta_8$ regulator at $\alpha=0.15$. Strict--full differences in percent.}
\label{tab:nu-theta8}
\small\renewcommand{\arraystretch}{0.95}\setlength{\tabcolsep}{3pt}
\begin{tabular}{@{}lrrr@{}}
\hline
 & DE2 & DE4 & DE6 \\
\hline
$\delta v_{\nu}$ & 0.1838 & 0.01711 & 0.02129 \\
$\delta z_{\nu}$ & 2.302 & 0.5152 & 0.4706 \\
$\delta w_{a\nu}$ & -- & 1.456 & 0.5075 \\
$\delta w_{b\nu}$ & -- & 9.959 & 6.203 \\
$\delta w_{c\nu}$ & -- & 12.07 & 5.917 \\
$\delta x_{a\nu}$ & -- & -- & 1.074 \\
$\delta x_{b\nu}$ & -- & -- & 5.922 \\
$\delta x_{c\nu}$ & -- & -- & 7.280 \\
$\delta x_{d\nu}$ & -- & -- & 6.532 \\
$\delta x_{e\nu}$ & -- & -- & 5.092 \\
$\delta x_{f\nu}$ & -- & -- & 5.761 \\
$\delta x_{g\nu}$ & -- & -- & 21.38 \\
$\delta x_{h\nu}$ & -- & -- & 16.64 \\
\hline
\end{tabular}
\end{articlecaption}
\end{minipage}\par
\clearpage
\twocolumngrid
\bibliography{Ising_DE6_strict_full}
\end{document}